\pdfoutput=1
\documentclass[twocolumn,twocolappendix]{aastex701}

\usepackage{amsmath}
\usepackage{microtype}

\shorttitle{The Candidate NS Companion to PG 0812+482}
\shortauthors{Wu et al.}

\newcommand{\gaia}{\textit{Gaia}}
\newcommand{\galex}{\textit{GALEX}}
\newcommand{\tess}{\textit{TESS}}
\newcommand{\wise}{\textit{WISE}}
\newcommand{\pgstar}{PG~0812+482}
\newcommand{\Teff}{\ensuremath{T_{\mathrm{eff}}}}
\newcommand{\logg}{\ensuremath{\log g}}
\newcommand{\logy}{\ensuremath{\log y}}
\newcommand{\Msun}{\ensuremath{M_{\odot}}}
\newcommand{\Rsun}{\ensuremath{R_{\odot}}}
\newcommand{\Lsun}{\ensuremath{L_{\odot}}}
\newcommand{\kms}{\ensuremath{\mathrm{km\,s^{-1}}}}
\newcommand{\masyr}{\ensuremath{\mathrm{mas\,yr^{-1}}}}
\newcommand{\Ks}{\ensuremath{K_{\mathrm{s}}}}
\newcommand{\GBP}{\ensuremath{G_{\mathrm{BP}}}}
\newcommand{\GRP}{\ensuremath{G_{\mathrm{RP}}}}
\newcommand{\fast}{\ensuremath{f_{\mathrm{ast}}}}
\newcommand{\ebv}{\ensuremath{E(B-V)}}
\newcommand{\plxc}{\ensuremath{\varpi_{\mathrm{c}}}}
\newcommand{\plxraw}{\ensuremath{\varpi_{\mathrm{raw}}}}
\newcommand{\dchisq}{\ensuremath{\Delta\chi^{2}}}

\begin{document}

\title{The Candidate Neutron-Star Companion to the sdB Star PG~0812+482: \gaia{} DR4 Constraints and Evolutionary Origin}

\author[orcid=0000-0002-3616-9268,gname=You,sname=Wu]{You Wu}
\affiliation{Key Laboratory of Space Astronomy and Technology, National Astronomical Observatories, Chinese Academy of Sciences, Beijing 100101, PR China}
\email[show]{wuyou@nao.cas.cn}

\author[orcid=0000-0002-2577-1990,gname=Jiao,sname=Li]{Jiao Li}
\affiliation{Yunnan Observatories, Chinese Academy of Sciences, Kunming 650216, PR China}
\affiliation{International Centre of Supernovae (ICESUN), Yunnan Key Laboratory of Supernova Research, Kunming 650216, PR China}
\affiliation{Key Laboratory for the Structure and Evolution of Celestial Objects, Chinese Academy of Sciences, Kunming 650216, PR China}
\email[show]{lijiao@ynao.ac.cn}

\author[orcid=0009-0006-9211-2860,gname=Hai-Liang,sname=Chen]{Hai-Liang Chen}
\affiliation{Yunnan Observatories, Chinese Academy of Sciences, Kunming 650216, PR China}
\affiliation{International Centre of Supernovae (ICESUN), Yunnan Key Laboratory of Supernova Research, Kunming 650216, PR China}
\affiliation{Key Laboratory for the Structure and Evolution of Celestial Objects, Chinese Academy of Sciences, Kunming 650216, PR China}
\affiliation{School of Astronomy and Space Science, University of Chinese Academy of Sciences, Beijing 100049, PR China}
\email{chenhl@ynao.ac.cn}

\author[orcid=0000-0001-8799-480X,gname=Changqing,sname=Luo]{Changqing Luo}
\affiliation{Key Laboratory of Space Astronomy and Technology, National Astronomical Observatories, Chinese Academy of Sciences, Beijing 100101, PR China}
\email{changqingluo@nao.cas.cn}

\author[orcid=0000-0002-1802-6917,gname=Chao,sname=Liu]{Chao Liu}
\affiliation{Key Laboratory of Space Astronomy and Technology, National Astronomical Observatories, Chinese Academy of Sciences, Beijing 100101, PR China}
\affiliation{School of Astronomy and Space Science, University of Chinese Academy of Sciences, Beijing 100049, PR China}
\affiliation{Institute for Frontiers in Astronomy and Astrophysics, Beijing Normal University, Beijing 102206, PR China}
\email[show]{liuchao@nao.cas.cn}

\correspondingauthor{You Wu, Jiao Li, Chao Liu}

\begin{abstract}
\pgstar{} is a pulsating hot subdwarf~B (sdB) star in a wide, near-circular
\gaia{} Data Release~4 (DR4) astrometric orbit ($P = 1003.89 \pm 5.27\,\mathrm{d}$;
$e < 0.107$, $95\%$).
The DR4 orbit and bias-corrected parallax yield a large astrometric mass
function ($\fast = 0.826^{+0.107}_{-0.091}\,\Msun$), and combining the parallax
with a 31-band optical--mid-infrared spectral energy distribution (SED) gives
an sdB radius of $R_1 = 0.1994^{+0.0084}_{-0.0078}\,\Rsun$. The SED shows no
infrared excess, ruling out single or multiple main-sequence stars massive
enough to account for the dynamical mass and pointing to an unseen compact
companion. Across published spectroscopic gravity estimates
($\logg = 5.13$--$5.50$), the median companion mass spans
$M_2 = 1.14$--$1.44\,\Msun$. Core helium burning disfavors the lowest-gravity
solutions, while the stable Roche-lobe overflow (RLOF) core-mass--period
relation at $1004\,\mathrm{d}$ favors the high-gravity end ($\logg = 5.50$),
giving $M_1 = 0.459^{+0.067}_{-0.058}\,\Msun$ and
$M_2 = 1.439^{+0.171}_{-0.148}\,\Msun$, consistent with a canonical
neutron-star mass. MESA tracks reproduce the observed sdB parameters, surface
helium abundance, and orbit via stable RLOF from a ${\sim}1.9$--$2.0\,\Msun$
donor followed by a post-detachment helium flash, making \pgstar{} a promising
wide sdB+neutron-star candidate. An ultramassive (${\sim}1.35\,\Msun$) white
dwarf remains allowed within $1\sigma$, although omitting the tentative DR4
parallax-bias correction would raise $M_2$ further. High-S/N blue-optical
spectra can test the predicted gravity, while precision radial velocities can
yield an orbital parallax independent of the \gaia{} parallax zero point.
\end{abstract}


\section{Introduction}
\label{sec:intro}

Hot subdwarf~B (sdB) stars are core-helium-burning stars on the extreme
horizontal branch that retain only very thin hydrogen-rich envelopes
(${\lesssim}0.01\,\Msun$; \citealt{Heber2016}). Stripping a red giant down to
such a thin envelope typically requires binary interaction
\citep{Han2002,Han2003}: common-envelope ejection leaves close binaries
with hour-to-day orbits, whereas stable Roche-lobe overflow (RLOF) produces
wide binaries with periods from hundreds of days up to ${\sim}2000\,\mathrm{d}$
\citep{Chen2013,Vos2019,Vos2020}. While most known sdB binaries host
main-sequence or white-dwarf (WD) companions, binary-evolution and
population-synthesis studies also predict a population of sdB stars with
neutron-star (NS) companions, including wide systems at
$P \simeq 700$--$1760\,\mathrm{d}$ formed via stable RLOF
\citep{Wu2018,Wu2020}. Observationally, however, no sdB+NS binary has yet been
confirmed: radial-velocity (RV) surveys such as MUCHFUSS targeted close,
large-RV-amplitude systems without finding an NS companion \citep{Geier2015}, whereas wide
sdB+NS binaries remain difficult to detect spectroscopically because their
multi-year orbits yield modest RV semi-amplitudes ($K_1 \sim 15$--$20\,\kms$)
and an NS companion emits negligible optical light.

High-precision astrometry from \gaia{} \citep{Gaia2016} is now opening this
long-period window. Using \gaia{} Data Release~3 (DR3), \citet{Geier2023} identified the first
wide astrometric candidate, BPS~BS~16981$-$0016, which \gaia{} Data Release~4
\citep[DR4;][]{GaiaDR42026a,Arenou2026} places at $P = 1137.9\,\mathrm{d}$ with
an astrometric mass function of $\fast = 0.667\,\Msun$ after parallax-bias
correction ($M_2 \approx 1.26\,\Msun$ for a canonical $0.47\,\Msun$ sdB
primary, or ${\approx}1.36\,\Msun$ for the $0.58^{+0.20}_{-0.15}\,\Msun$
estimate of \citealt{Geier2023}). Within the same release, the pulsating sdB star \pgstar{} ($G = 15.18\,\mathrm{mag}$;
\gaia{} DR4~931348922106072704) appears in a near-circular $1003.89\,\mathrm{d}$
orbit with $\fast \simeq 0.83\,\Msun$. Its larger mass function
makes \pgstar{} a compelling wide sdB+NS candidate, complementing the DR4
dormant black-hole binaries with hot-subdwarf primaries \citep{GaiaBH2026b}.

Prior to DR4, \pgstar{} was a known pulsating hot subdwarf without a confirmed
orbit. First cataloged in the Palomar--Green survey \citep{Green1986} and
classified as sdB5.5~He3~VII \citep{Zou2024}, it exhibits two $g$-mode
pulsations ($96$--$120\,\mathrm{min}$) in \tess{} photometry
\citep[TIC~461658287;][]{Uzundag2024} and an elevated \gaia{} DR3
renormalized unit-weight error ($\mathrm{RUWE} = 3.193$; \citealt{GaiaDR32023}).
Published optical spectra agree on effective temperature
($\Teff = 24\,300$--$25\,000\,\mathrm{K}$) but span a wide gravity range,
$\logg = 5.13$--$5.50$
\citep{Ostensen2010,Lei2019,Luo2019,Luo2021,Zhang2025,Zhao2026}, while archival
RV checks proved inconclusive \citep{Geier2022,Zhang2023,He2025,Zhao2026}.
Shortly after DR4, three non-refereed notes inferred companion masses of
$1.43$--$1.67\,\Msun$ by assuming a canonical sdB mass
\citep{Wilson2026,Taubenheim2026,Russell2026}, with the spread driven mainly by
different treatments of the tentative DR4 parallax zero point.

Resolving the nature and origin of \pgstar{} requires moving beyond a
fixed-mass estimate. In Section~\ref{sec:obs}, we combine \gaia{} DR4
astrometry, the broadband optical--mid-infrared spectral energy distribution
(SED), and published spectroscopy to infer the component masses without
assuming an sdB mass, quantify the gravity-scale and parallax zero-point
systematics, and exclude luminous single or multiple companions. In
Section~\ref{sec:evolution}, we compare the system against stable-RLOF models,
derive a distance-independent gravity prediction, and test with MESA
binary-evolution tracks whether stable RLOF can produce a hot sdB star in this
wide orbit. Finally, in Section~\ref{sec:discussion}, we evaluate the NS versus
massive-WD hypotheses in the broader wide-sdB and Galactic context, check the
orbit against archival RVs, and outline decisive follow-up observations.
\section{Observational Constraints}
\label{sec:obs}

\subsection{Astrometric Orbit and Parallax}
\label{sec:gaia}

\gaia{} DR4 provides a well-constrained, unflagged astrometric orbital solution
for \pgstar{} in the non-single-star (NSS) catalog (\citealt{Arenou2026};
Table~\ref{tab:gaia_nss}), with a significance of $62.1$, goodness of fit
$\mathrm{GoF} = 2.40$, and transit unit-weight error $\mathrm{TUWE} = 1.08$
across 609 good along-scan observations (for NSS quality metrics, see
\citealt{Halbwachs2023}). The catalog
orbit has period $P = 1003.89 \pm 5.27\,\mathrm{d}$, photocenter semimajor axis
$a_0 = 1.4164 \pm 0.0228\,\mathrm{mas}$, eccentricity
$e = 0.0398 \pm 0.0391$ (consistent with a circular orbit; $95\%$ upper limit
$e < 0.107$), and inclination $i = 121.23^\circ \pm 1.81^\circ$. A same-data refit to the
74 \gaia{} DR4 transit-binned observations archived by \citet{Taubenheim2026}
recovers the same orbit (Appendix~\ref{sec:app_astrom},
Figure~\ref{fig:astrometry_refit}), and 18 archival RV epochs provide a
consistent phase-folded check (Section~\ref{sec:discussion},
Appendix~\ref{sec:app_rv}).

Following the \gaia{} DR4 parallax-bias
recipe\footnote{\href{https://www.cosmos.esa.int/web/gaia/dr4-parallax-bias-correction}{\nolinkurl{https://www.cosmos.esa.int/web/gaia/}\hfil\break\nolinkurl{dr4-parallax-bias-correction}}}
\citep{Lindegren2026} and the uncertainty treatment of
\citet[][Section~2.1]{GaiaBH2026b}, we subtract
\texttt{tentative\_\allowbreak parallax\_\allowbreak bias}
($-0.052\,\mathrm{mas}$) from the catalog parallax
$\plxraw = 0.7171 \pm 0.0295\,\mathrm{mas}$ and add a $7\,\mu\mathrm{as}$
external floor in quadrature:
\begin{equation}
\plxc = 0.7692 \pm 0.0303\,\mathrm{mas},
\label{eq:plxc}
\end{equation}
corresponding to $d_{\mathrm{c}} = 1300^{+53}_{-49}\,\mathrm{pc}$. This floor
captures only nominal calibration scatter, and the tentative bias, calibrated
mainly on single-star solutions, is roughly twice the typical DR3 offset
\citep{Lindegren2021}. The spectroscopic gravity scale and the parallax zero
point are therefore the two leading sources of systematic uncertainty in $M_2$. Adopting $\plxc$ is the conservative choice here, as omitting the
bias correction yields larger inferred companion masses
(Section~\ref{sec:masses_sed}). All dynamical inferences below adopt the
catalog orbital solution together with its full $3 \times 3$ NSS covariance for
$(\plxc, a_0, P)$.

\subsection{Spectroscopy, Broadband SED, and Joint Mass Inference}
\label{sec:methods}

\begin{figure*}[t]
\centering
\includegraphics[width=0.88\textwidth]{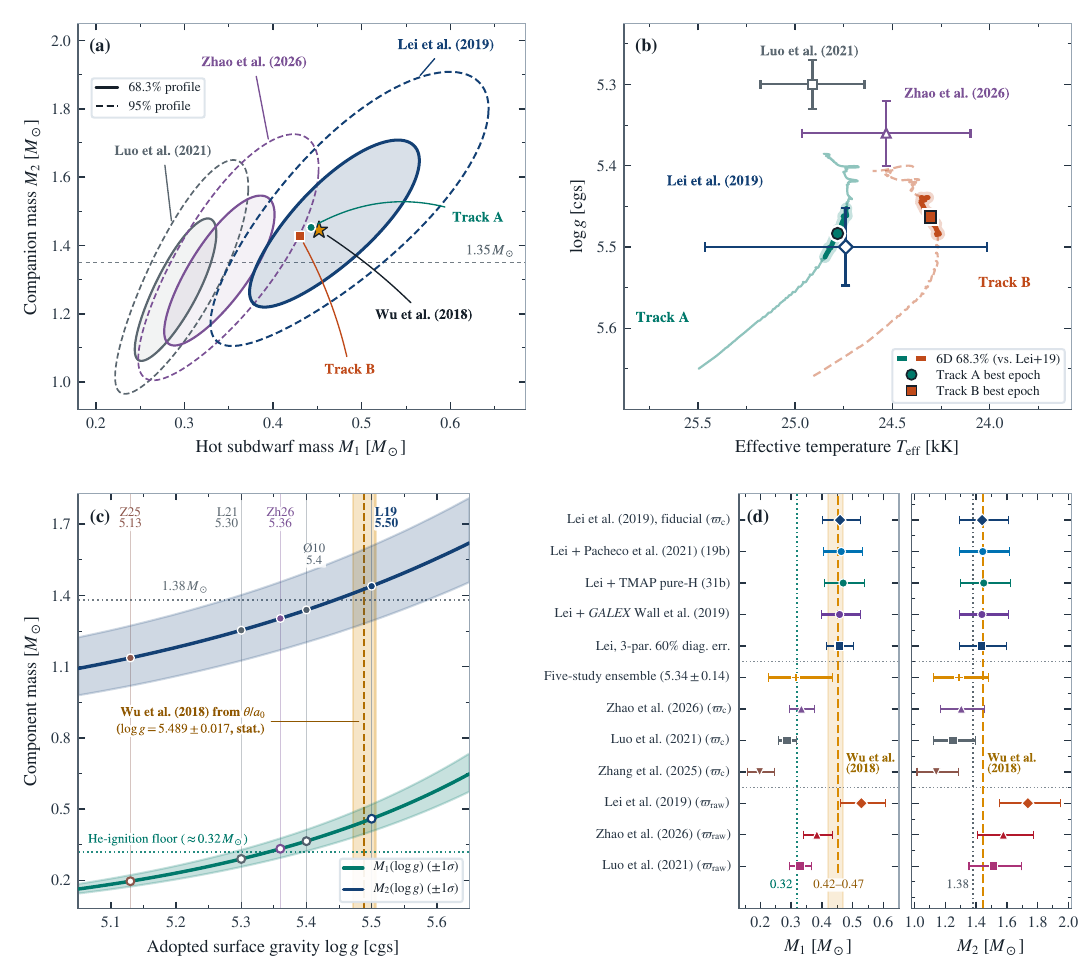}
\caption{Present-day mass constraints, gravity dependence, and systematic
sensitivity of \pgstar{} (evolutionary overlays preview
Section~\ref{sec:evolution}).
(a)~Exact 2D profile-likelihood contours ($68.3\%$ filled, $95\%$ dashed) in
$(M_1, M_2)$ for the three higher-gravity LAMOST scales
(Table~\ref{tab:obs_masses}), compared with the \citet{Wu2018} benchmark (gold
star: $0.452, 1.445\,\Msun$), MESA Tracks~A and B, and the observed $1.35\,\Msun$
ultramassive-WD edge.
(b)~Kiel diagram comparing the same three LAMOST scales with
core-helium-burning Tracks~A and B (from the zero-age extreme horizontal branch
to central helium mass fraction $Y_{\mathrm{c}} = 0.20$); bold segments mark the
six-dimensional (6D) $68.3\%$ region ($\dchisq \le 7.04$ relative to
\citealt{Lei2019}), and filled symbols mark the best-fitting epochs.
(c)~Continuous $M_1(\logg)$ and $M_2(\logg)$ medians and $1\sigma$ bands (using
the \citealt{Lei2019} $R_1$ at $\plxc$ with a $0.04\,\mathrm{dex}$ gravity
error), compared with the five published gravities in
Table~\ref{tab:obs_masses}, the distance-independent prediction
$\logg_{\mathrm{pred}} = 5.489 \pm 0.017$ (gold band;
Section~\ref{sec:evolution}, Equation~\ref{eq:logg_pred}), the
${\approx}0.32\,\Msun$ core-helium-ignition floor \citep{Han2002,Han2003}, and
the $1.38\,\Msun$ non-rotating single-WD mass limit.
(d)~Marginal $M_1$ and $M_2$ medians and $1\sigma$ intervals for representative
systematic tests (Tables~\ref{tab:obs_masses} and \ref{tab:sensitivity}),
compared with the \citet{Wu2018} benchmark (gold dashed), the $0.32\,\Msun$
ignition floor, the $0.42$--$0.47\,\Msun$ wide-RLOF range \citep{Chen2013}, and
$1.38\,\Msun$.}
\label{fig:constraints}
\end{figure*}

To break the mass degeneracy of the astrometric orbit without assuming a
canonical sdB mass, we combine published optical spectroscopy with a broadband
SED. Five studies report optical atmospheric parameters for \pgstar{}
(Table~\ref{tab:obs_masses}): four from the Large Sky Area Multi-Object Fiber
Spectroscopic Telescope \citep[LAMOST;][]{Cui2012}, based on \texttt{XTgrid}
non-LTE (NLTE) fits \citep{Lei2019,Luo2021,Zhang2025} or an
\texttt{XTgrid}-trained convolutional neural network \citep{Zhao2026}, together
with an earlier Nordic Optical Telescope (NOT) estimate \citep{Ostensen2010}.
Although the published effective temperatures are broadly consistent, the
LAMOST gravities span $0.37\,\mathrm{dex}$, a spread much larger than their
$0.03$--$0.09\,\mathrm{dex}$ formal uncertainties
(Figure~\ref{fig:constraints}c); even \citet{Lei2019} and \citet{Luo2021},
who ran \texttt{XTgrid} on overlapping spectra, differ by $0.20\,\mathrm{dex}$
(Figure~\ref{fig:constraints}b).
Because no single scale can yet be preferred, we infer the component masses
separately for each of the four LAMOST solutions, construct continuous
$M_1(\logg)$ and $M_2(\logg)$ relations, and include the approximate NOT
estimate only in a descriptive five-study summary (Table~\ref{tab:obs_masses}).

\begin{deluxetable*}{@{}llcccccc@{}}[t]
\tabletypesize{\scriptsize}
\tablewidth{0pt}
\setlength{\tabcolsep}{2.8pt}
\tablecaption{Published Optical Atmospheric Parameters, Joint Photometric--\gaia{} DR4 Masses, and Stable-RLOF Benchmark Tests for \pgstar{}\label{tab:obs_masses}}
\tablehead{
\colhead{Reference} & \colhead{Spectrum / obsid (S/N)} & \colhead{$\Teff$} & \colhead{$\logg$} & \colhead{$R_1$} & \colhead{$M_1$} & \colhead{$M_2$} & \colhead{$\dchisq_{\mathrm{W18}}$\tablenotemark{a}} \\
\colhead{} & \colhead{} & \colhead{(K)} & \colhead{(cgs)} & \colhead{($\Rsun$)} & \colhead{($\Msun$)} & \colhead{($\Msun$)} & \colhead{(2D)}
}
\startdata
\textbf{\citet{Lei2019}}\tablenotemark{b} & LAMOST 198809068 (41) & $24\,740 \pm 610$ & $5.50 \pm 0.04$ & $\mathbf{0.1994^{+0.0084}_{-0.0078}}$ & $\mathbf{0.459^{+0.067}_{-0.058}}$ & $\mathbf{1.439^{+0.171}_{-0.148}}$ & \textbf{0.060} \\
\citet{Zhao2026} & LAMOST 401609068 (43) & $24\,532 \pm 433$ & $5.36 \pm 0.04$ & $0.1997^{+0.0083}_{-0.0077}$ & $0.333^{+0.043}_{-0.038}$ & $1.304^{+0.154}_{-0.133}$ & 9.01 \\
\citet{Luo2021} & LAMOST 198809068/496309068 & $24\,911 \pm 267$ & $5.30 \pm 0.03$ & $0.1981^{+0.0082}_{-0.0076}$ & $0.286^{+0.032}_{-0.028}$ & $1.249^{+0.146}_{-0.126}$ & 34.22 \\
\citet{Zhang2025} & LAMOST 496309068 & $24\,345 \pm 782$ & $5.13 \pm 0.09$ & $0.2002^{+0.0085}_{-0.0079}$ & $0.197^{+0.049}_{-0.039}$ & $1.141^{+0.147}_{-0.125}$ & 15.17 \\
\citet{Ostensen2010} & NOT optical & ${\approx}25\,000$ & ${\approx}5.4$ & \nodata & \nodata & \nodata & \nodata \\
\hline
Five-study ensemble\tablenotemark{c} & Unweighted mean $\pm$ SD & $24\,706 \pm 269$ & $5.34 \pm 0.14$ & $0.1989^{+0.0082}_{-0.0076}$ & $0.315^{+0.120}_{-0.087}$ & $1.288^{+0.196}_{-0.163}$ & \nodata \\
\enddata
\tablecomments{Joint posterior medians and 16th--84th percentiles (31-band CK04 SED, $\plxc$); boldface highlights the working scale in Section~\ref{sec:evolution}. The \citet{Luo2021} row lists DR7 entry~1; entry~2 and excluded catalogs are documented in Appendix~\ref{sec:app_rv}.}
\tablenotetext{a}{Exact 2D observational profile $\dchisq$ at the \citet{Wu2018} masses $(0.4518, 1.4451)\,\Msun$ (Section~\ref{sec:evolution}).}
\tablenotetext{b}{Published $60\%$ formal errors are scaled to $1\sigma$ (dividing by $0.842$) in the inference (Table~\ref{tab:sensitivity}).}
\tablenotetext{c}{Descriptive unweighted summary; not a formal joint posterior because the LAMOST studies share spectra.}
\end{deluxetable*}

To measure the reddening $\ebv$ and angular radius $\theta = R_1 / d$, and to
constrain any companion contribution to the SED independently of the orbit, we
assemble a 31-band
optical--mid-infrared (MIR) SED ($0.35$--$4.6\,\mu\mathrm{m}$;
Figure~\ref{fig:sed}a; Table~\ref{tab:sed_phot}), combining optical survey
photometry with UKIRT Hemisphere Survey (UHS) DR3 $JHK$ and deblended unWISE
$W1, W2$ fluxes in place of shallower or blended 2MASS and AllWISE
measurements. Standard calibration floors are included, while two
dead-time-corrected \galex{} bands enter only in a 33-band UV check
(calibration and passband details in Appendix~\ref{sec:app_phot}). Synthetic
magnitudes adopt the \citet[][G23; $R_V = 3.1$]{Gordon2023} extinction law
within each passband integral. Our fiducial fit uses the solar-metallicity
CK04 ATLAS9 grid \citep{Castelli2004} at its $\logg = 5.0$ ceiling
(extrapolating to $\logg = 5.5$ shifts $\theta$ by only $+0.4\%$), whereas the
spectroscopic $\logg$ enters the mass inversion directly
(Equation~\ref{eq:r1m1}). To test NLTE and band-selection systematics at the
published spectroscopic gravities, we also fit solar-metallicity NLTE sdB
models \citep[][19 optical bands]{Pacheco2021}, pure-H NLTE T\"ubingen
Model-Atmosphere Package models
\citep[TMAP, 31 bands;][]{Werner2003,Ringat2012}, and a matched 19-band CK04
control (Table~\ref{tab:sensitivity}).

Combining the SED angular radius $\theta$, the \gaia{} parallax $\plxc$, and
the spectroscopic surface gravity $g = 10^{\logg}$ yields the primary radius
and mass:
\begin{equation}
\frac{R_1}{\Rsun} = 0.21503\,\frac{\theta / \mu\mathrm{as}}{\plxc / \mathrm{mas}},
\qquad
M_1 = \frac{g\,R_1^{2}}{G},
\label{eq:r1m1}
\end{equation}
where the numerical prefactor converts $\theta/\plxc$ (in $10^{-3}\,\mathrm{au}$)
to solar radii. Because the companion contributes negligible $G$-band light
(verified in Section~\ref{sec:masses_sed}), the photocenter tracks the sdB
primary, so $a_1 / \mathrm{au} = a_0 / \plxc$ gives the physical
semimajor axis of the primary orbit. Kepler's third law then defines the
astrometric mass function,
\begin{equation}
\fast = \frac{(a_0 / \plxc)^{3}}{(P / 365.25\,\mathrm{d})^{2}}\,\Msun
      = \frac{M_2^{3}}{(M_1 + M_2)^{2}},
\label{eq:fast}
\end{equation}
which solves uniquely for $M_2$ at a given $M_1$---without the $\sin^3 i$
projection factor of radial-velocity orbits, because astrometry measures the
true $a_0$.

Rather than propagating $R_1$ and $\fast$ separately, we infer the component
masses jointly for each gravity scale by combining three likelihoods: the
Gaussian spectroscopic $(\Teff, \logg)$ constraint, the $3 \times 3$ \gaia{}
covariance for $(\plxc, a_0, P)$, and the 31-band SED photometry, with flat
priors and no sdB-mass or companion-type assumptions (sampling and
profile-likelihood details in Appendix~\ref{sec:app_sens}). This joint
treatment is essential because the shared parallax couples $R_1$
($\propto \plxc^{-1}$) and $\fast$ ($\propto \plxc^{-3}$; $\rho \approx 0.89$),
making $M_1$ and $M_2$ strongly correlated ($\rho \approx 0.79$, reflected in
the diagonally tilted contours of Figure~\ref{fig:constraints}a).

\subsection{Component Masses, Systematics, and Companion Light Limits}
\label{sec:masses_sed}

Across all published gravities, the 31-band SED and \gaia{} DR4 parallax
fix $R_1 \approx 0.20\,\Rsun$ (within $1.1\%$ across scales;
Table~\ref{tab:obs_masses}), while the astrometric orbit independently sets
$\fast = 0.826^{+0.107}_{-0.091}\,\Msun$. Because $R_1$ is nearly constant, the
inferred masses are governed by the adopted surface gravity.
Figure~\ref{fig:constraints}c illustrates this dependence with continuous
$M_1(\logg)$ and $M_2(\logg)$ curves: as $\logg$ increases across the published
LAMOST range ($5.13$--$5.50$), $M_1 \propto 10^{\logg}$ rises from $0.197$ to
$0.459\,\Msun$---crossing the ${\approx}0.32\,\Msun$ core-helium-ignition floor
near $\logg \approx 5.35$---while median $M_2$ climbs from $1.141$ to
$1.439\,\Msun$, moving from the massive-WD/NS overlap to the canonical NS mass.
At the upper end of this sequence, adopting the \citet[][$\logg = 5.50$]{Lei2019}
scale, which yields a canonical-mass sdB primary (Section~\ref{sec:evolution}),
gives
\begin{align}
\theta &= 0.7134 \pm 0.0079\,\mu\mathrm{as}, \quad R_1 = 0.1994^{+0.0084}_{-0.0078}\,\Rsun, \nonumber \\
M_1 &= 0.459^{+0.067}_{-0.058}\,\Msun, \quad M_2 = 1.439^{+0.171}_{-0.148}\,\Msun,
\label{eq:lei_results}
\end{align}
with secondary parameters listed in Appendix~\ref{sec:app_sens}. Even at this
high-gravity endpoint, the observed $1.35\,\Msun$ ultramassive-WD edge still
cuts the $68.3\%$ contour in Figure~\ref{fig:constraints}a ($\dchisq = 0.33$).

To test the robustness of these mass constraints against modeling assumptions
and the parallax zero point, Figure~\ref{fig:constraints}d compares
representative configurations from our systematic suite (full grid in
Table~\ref{tab:sensitivity}). Varying non-parallax
choices---the atmosphere grid, extinction assumptions, UV photometry, and error
treatment---leaves the inferred masses virtually unchanged, keeping $R_1$
within $\pm 1.5\%$ and $M_2$ within $\pm 0.015\,\Msun$ of the \citet{Lei2019}
baseline (top group). The middle and bottom groups show the two dominant systematics: the LAMOST
gravity spread lowers $M_2$ toward the massive-WD regime, whereas omitting the
tentative bias correction raises it. Dropping the correction reduces the
parallax by ${\approx}7\%$ and increases both $\fast$ ($\propto \varpi^{-3}$,
to $1.02\,\Msun$) and $M_1$ ($\propto \varpi^{-2}$); median $M_2$ consequently
rises by $+0.24$--$0.30\,\Msun$ across published gravities, placing all three
raw-parallax rows above $1.5\,\Msun$ ($1.51$--$1.74\,\Msun$, reaching
$M_1 = 0.53\,\Msun$ and $M_2 = 1.74\,\Msun$ under \citealt{Lei2019}).

\begin{figure*}[t]
\centering
\includegraphics[width=0.88\textwidth]{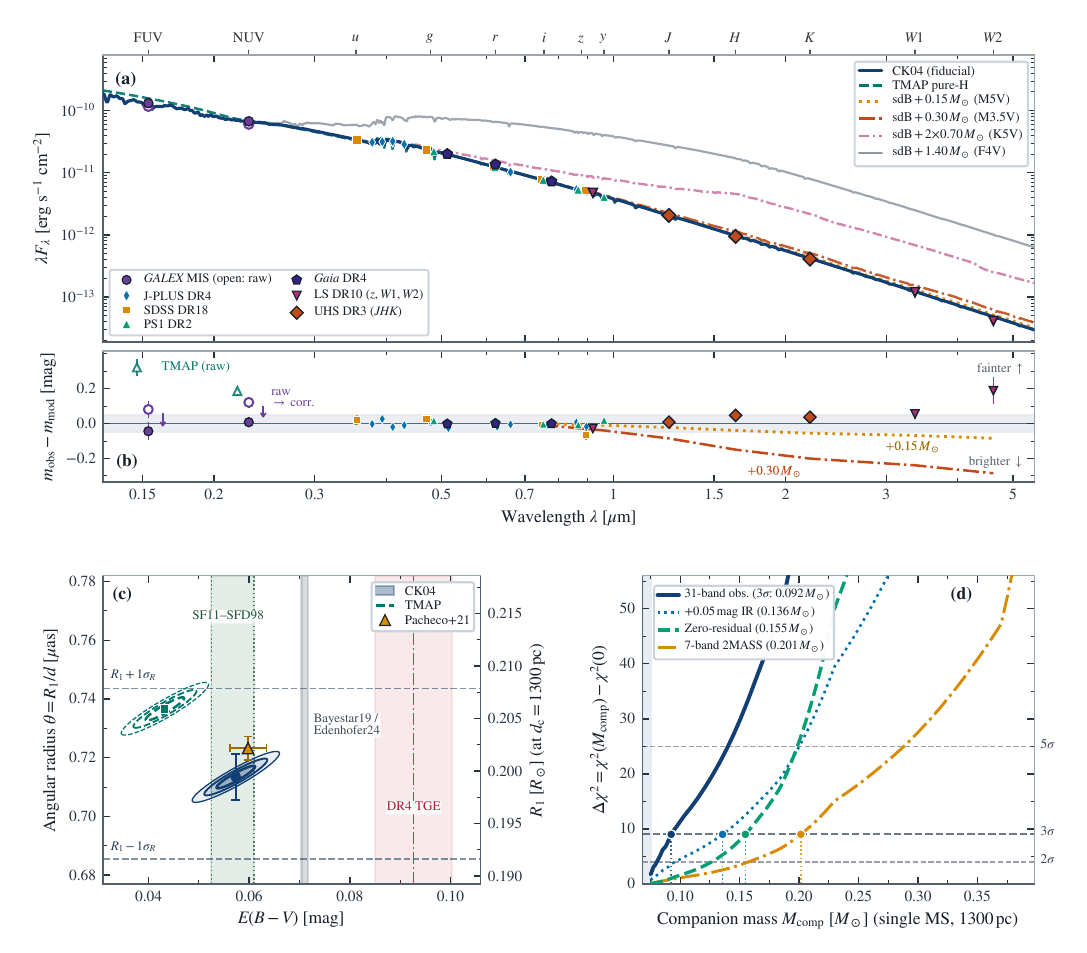}
\caption{Broadband $0.15$--$4.6\,\mu\mathrm{m}$ SED and companion limits at
fixed $\Teff = 24\,532\,\mathrm{K}$ (\citealt{Lei2019} joint median;
$d_{\mathrm{c}} = 1300\,\mathrm{pc}$).
(a)~Reddened single-sdB and binary $\lambda F_\lambda$ models (G23, $R_V = 3.1$)
compared with the 33 primary bands (filled; open symbols show \galex{} before
dead-time correction).
(b)~Residuals relative to the 31-band CK04 fit (gray band:
$\pm 0.05\,\mathrm{mag}$), $+0.15$ and $+0.30\,\Msun$ companion curves, and raw
\galex{} residuals against pure-H TMAP (open teal triangles).
(c)~Fixed-$\Teff$ $1, 2, 3\sigma$ contours in $(\ebv, \theta)$ (right axis:
$R_1$ at $1300\,\mathrm{pc}$), external dust maps, and the parallax-dominated
$R_1 \pm 1\sigma_R$ range (Equation~\ref{eq:lei_results}). The CK04 vertical
error bar includes the $\Teff$ uncertainty ($\pm 0.0079\,\mu\mathrm{as}$),
while the TMAP and \citet{Pacheco2021} points are shown at fixed $\Teff$ and
$\logg = 5.36$ (see Table~\ref{tab:sensitivity} for profiled $\logg = 5.50$
fits).
(d)~Single main-sequence companion $\dchisq$ curves for the 31-band SED and
legacy 7-band 2MASS comparison (circles mark $3\sigma$, $\dchisq = 9$; gray
shading marks the $<0.075\,\Msun$ brown-dwarf regime;
Appendix~\ref{sec:app_phot}).}
\label{fig:sed}
\end{figure*}

The broadband SED in Figure~\ref{fig:sed} both validates our single-sdB radius
model and tightly constrains any luminous companion (details in
Appendix~\ref{sec:app_phot}). In Figure~\ref{fig:sed}a,b, the 31-band CK04
model reproduces the optical--MIR photometry well, with residuals across the
optical and $J$ bands generally within $\pm 0.05\,\mathrm{mag}$. In the
ultraviolet, metal-line blanketing in CK04 together with the
\citet{Wall2019} dead-time correction eliminates the raw \galex{} deficit seen
relative to pure-H TMAP (Figure~\ref{fig:sed}b), without materially shifting
$\theta$ (Table~\ref{tab:sensitivity}). In the $(\ebv, \theta)$ plane
(Figure~\ref{fig:sed}c), the inferred reddening
($\ebv = 0.0573 \pm 0.0052\,\mathrm{mag}$) lies closer to the central values of
lower-extinction 2D dust maps (SF11, \mbox{\citealt{Schlafly2011}}; SFD98,
\citealt{Schlegel1998}) than to higher-extinction 3D or \gaia{} DR4 Total
Galactic Extinction (TGE) maps, while the $\pm 1.1\%$ SED uncertainty in
$\theta$ lies well within the parallax-dominated $\pm 4.1\%$ $R_1$ envelope.

In the infrared, no excess emission is detected: UHS $H, K$ and unWISE
$W1, W2$ all lie slightly fainter than the single-sdB model, opposite to the
brightening expected from a cool companion (Figure~\ref{fig:sed}b,
Table~\ref{tab:sed_phot}). Adding main-sequence (MS) companions modeled with
\citet{Pecaut2013} stellar parameters and BT-Settl \citep{Allard2012} or cool
CK04 spectra drives $\dchisq$ steeply upward (Figure~\ref{fig:sed}d), yielding
a nominal $3\sigma$ upper limit of $0.092\,\Msun$. Adding a
$0.05\,\mathrm{mag}$ infrared error floor relaxes this observational limit to
$0.136\,\Msun$, while a zero-residual single-sdB simulation gives an expected
sensitivity of $0.155\,\Msun$. Luminous MS configurations massive enough to
account for the dynamical mass---such as a $1.40\,\Msun$ F4V star, a
$2 \times 0.70\,\Msun$ K5V pair (Figure~\ref{fig:sed}a), or a
$3 \times 0.47\,\Msun$ M1.5V triple---far exceed the observed fluxes and are
ruled out. By contrast, a neutron star is photometrically dark across these
bands, and even hot massive oxygen--neon (ONe) white dwarfs
(${\le}200\,\mathrm{kK}$; \citealt{Camisassa2019,Althaus2022}) remain
consistent with the UV and optical photometry because of their small radii
(${\lesssim}0.006\,\Rsun$). These same limits also validate the negligible-light
assumption behind Equation~(\ref{eq:fast}): in the $G$ band, photocenter
dilution is zero for a neutron star, ${\le}0.17\%$ for any allowed MS star or
cool WD, and at most $1.9\%$ even for an ultra-hot single massive WD. Because
companion light always pulls the photocenter toward the barycenter and lowers
$a_0$, neglecting it makes our inferred $M_2$ values conservative. Taken
together, the \gaia{} DR4 orbit and broadband SED point to an unseen compact
companion.
\section{Evolutionary Interpretation}
\label{sec:evolution}

\begin{figure*}[t]
\centering
\includegraphics[width=0.98\textwidth]{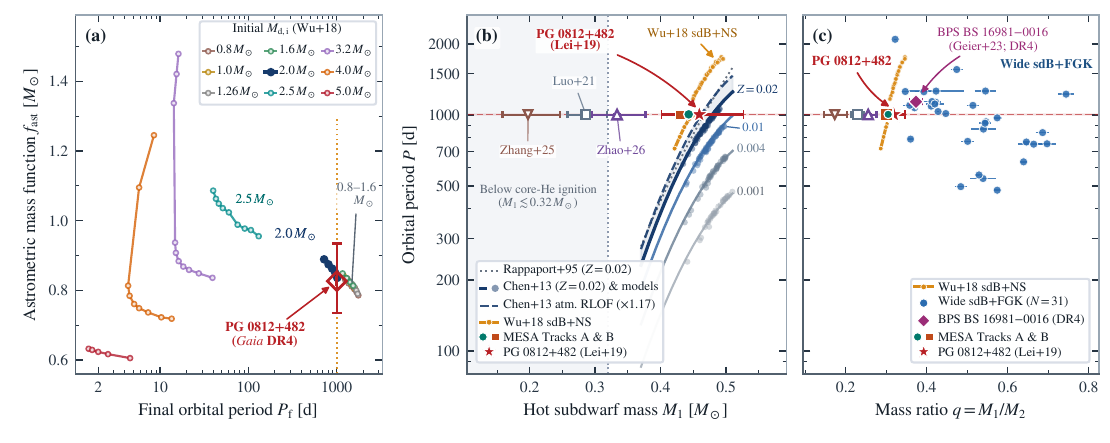}
\caption{Stable-RLOF benchmark and wide-sdB population context for \pgstar{}
(bias-corrected $\plxc$; panels~(b)--(c) are discussed in
Section~\ref{sec:discussion}).
(a)~\citet[][Table~1]{Wu2018} grid versus \pgstar{} in the $\logg$-independent
$(P_{\mathrm{f}}, \fast)$ plane (crimson diamond with $1\sigma$ $\fast$ bar;
dotted line at $P = 1003.89\,\mathrm{d}$), highlighting the $2.0\,\Msun$
sequence (bold navy, rightmost node at $P_{\mathrm{i}} = 100\,\mathrm{d}$),
which brackets \pgstar{} and yields the $P_{\mathrm{i}} = 97.9\,\mathrm{d}$
benchmark (gold star in Figure~\ref{fig:constraints}a).
(b)~Primary mass versus orbital period (dashed crimson line: \gaia{} DR4
period) comparing \pgstar{} across LAMOST gravities and MESA Tracks~A and B
with degenerate-core relations \citep{Rappaport1995}, MS-accretor models
\citep{Chen2013}, and the sdB+NS tracks; shading marks
$M_1 \lesssim 0.32\,\Msun$ \citep{Han2002,Han2003}.
(c)~Mass ratio $q = M_1/M_2$ versus period comparing \pgstar{} (symbols as in
panel~b; Tracks~A and B overlap near $q \approx 0.30$) with 31 solved wide sdB+FGK binaries
(\citealt{Vos2019,Molina2026}, excluding pre-WD HE~0430$-$2457;
\citealt{Vos2018}), DR4-updated BPS~BS~16981$-$0016 (\citealt{Geier2023};
DR4: \citealt{Arenou2026}, $M_1 = 0.47\,\Msun$), and the sdB+NS tracks.}
\label{fig:wide_sdb_context}
\end{figure*}

The wide, near-circular $1004\,\mathrm{d}$ orbit of \pgstar{} is characteristic
of stable RLOF from a red-giant-branch (RGB) donor. In this channel, a
core-mass--period relation shaped by metallicity and mass-transfer physics
links the stripped sdB mass to the final orbital period (\citealt{Rappaport1995};
\mbox{\citealt{Tauris1999}}; \citealt{Chen2013,Vos2020}). To test this scenario
without relying on spectroscopic $\logg$, Figure~\ref{fig:wide_sdb_context}a
compares the \gaia{} DR4 $(P, \fast)$ measurement (at $\plxc$) with
the solar-metallicity sdB+NS grid of \citet{Wu2018}
(initial donor mass $M_{\mathrm{d,i}} = 0.8$--$5.0\,\Msun$ with a $1.4\,\Msun$ NS). In this plane,
low-mass donors with degenerate helium cores ($0.8$--$1.6\,\Msun$) terminate at
$P_{\mathrm{f}} \ge 1168\,\mathrm{d}$, whereas higher-mass donors
($2.5$--$5.0\,\Msun$) ignite helium non-degenerately at smaller radii and end
at $P_{\mathrm{f}} \le 131\,\mathrm{d}$. Only the $2.0\,\Msun$ sequence---near
the helium-flash transition mass $M_{\mathrm{HeF}}$---falls within this period
gap ($P_{\mathrm{f}} = 721$--$1015\,\mathrm{d}$) and passes through
the \gaia{} DR4 measurement. Interpolating along this sequence to
$P = 1003.89\,\mathrm{d}$ (between $P_{\mathrm{i}} = 90$ and $100\,\mathrm{d}$)
gives $P_{\mathrm{i}} = 97.9\,\mathrm{d}$, $M_1 = 0.452\,\Msun$,
$M_2 = 1.445\,\Msun$, and $\fast = 0.839\,\Msun$. In the $(M_1, M_2)$ plane,
this benchmark lies inside the \citet{Lei2019} $68.3\%$ contour
($\dchisq_{\mathrm{W18}} = 0.060$; Figure~\ref{fig:constraints}a), whereas the
lower-gravity LAMOST scales deviate strongly (Table~\ref{tab:obs_masses}).

This benchmark also yields a gravity prediction that is independent of the
uncertain parallax zero point. Because both the angular radius
$\theta = R_1 / d$ and the photocenter semimajor axis $a_0 = a_1 / d$ scale
inversely with distance, their ratio $\theta / a_0 = R_1 / a_1$ cancels the
parallax exactly. Combined with the \citet{Wu2018} masses and the orbital period $P$, which fix
$a_1$, our measured $\theta$ and $a_0$ (in matching angular units) give
\begin{equation}
g_{\mathrm{pred}} = \frac{G M_1}{a_1^{2}}\left(\frac{a_0}{\theta}\right)^{2}
\Rightarrow \logg_{\mathrm{pred}} = 5.489 \pm 0.017
\label{eq:logg_pred}
\end{equation}
(statistical only; $5.49 \pm 0.04$ when allowing for a ${\pm}0.025\,\Msun$
theoretical spread in the predicted sdB mass; Figure~\ref{fig:constraints}c).
Moreover, because $a_1$ varies only weakly with companion mass at fixed $P$ and
$M_1$, changing $M_2$ across $1.35$--$1.70\,\Msun$ shifts $\logg_{\mathrm{pred}}$ by
only $+0.03$ to $-0.07\,\mathrm{dex}$ (keeping it within $5.42$--$5.52$).
Equation~(\ref{eq:logg_pred}) therefore provides a parallax-independent test of
the stable-RLOF channel, predicting a surface gravity closest to
\citet{Lei2019} (Section~\ref{sec:discussion}).

\begin{figure*}[t]
\centering
\includegraphics[width=0.94\textwidth]{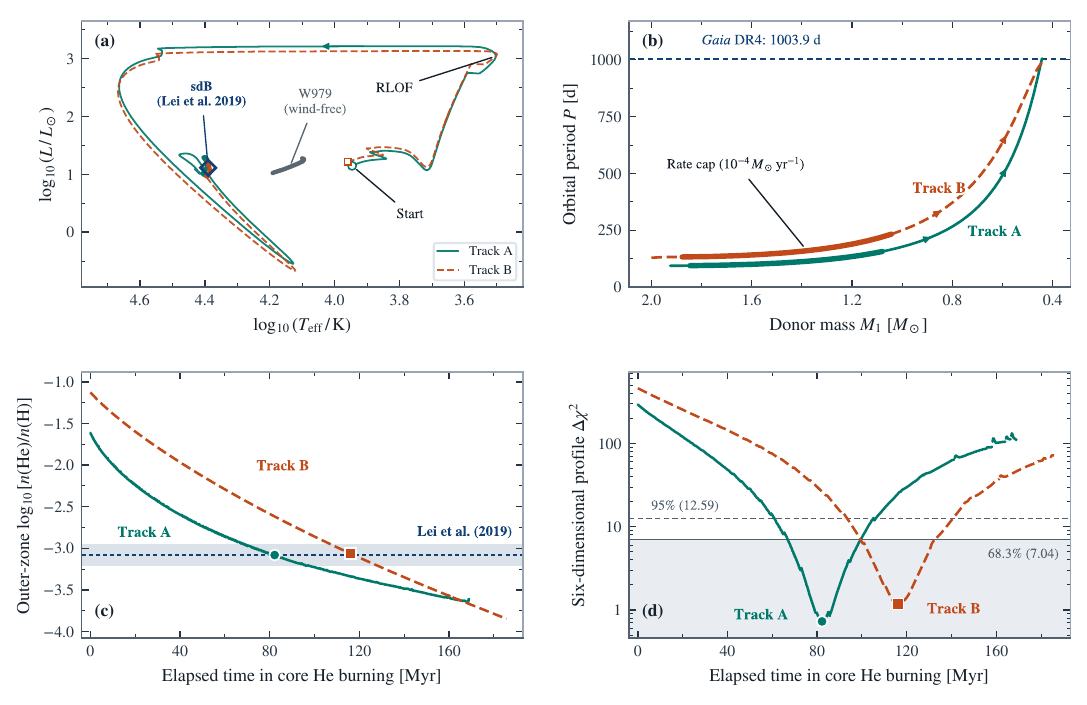}
\caption{MESA evolutionary histories for Tracks~A (teal solid, circles) and B
(rust dashed, squares).
(a)~Hertzsprung--Russell diagram through RGB RLOF to core helium burning (thick
segments), compared with \citet{Lei2019} (diamond) and wind-free control
\texttt{W979} (gray).
(b)~Orbital period versus donor mass $M_1$ relative to
$P = 1003.89\,\mathrm{d}$ (dashed line); thick segments mark transfer at the
$10^{-4}\,\Msun\,\mathrm{yr}^{-1}$ ceiling.
(c)~Outer-zone $\logy$ during core helium burning compared with \citet{Lei2019}
($-3.08 \pm 0.13\,\mathrm{dex}$ band) and best-fitting epochs (filled symbols).
(d)~Six-dimensional profile $\dchisq$ versus elapsed core-helium-burning time, showing the
$68.3\%$ ($7.04$, shaded) and $95\%$ ($12.59$) thresholds and best-fitting epochs.}
\label{fig:mesa}
\end{figure*}

Matching the \gaia{} orbit and component masses does not by itself guarantee a
hot sdB star. We therefore use MESA \texttt{r7684}
\citep[matching \citealt{Wu2018}, cross-checked with \texttt{r24.08.1};][]{Paxton2011,Paxton2013,Paxton2015,Paxton2018,Paxton2019,Jermyn2023}
to test whether stable RLOF can simultaneously reproduce six observables:
$\Teff$, $R_1$, $\logg$, $P$, $\fast$, and the surface helium abundance
$\logy \equiv \log_{10}[n(\mathrm{He})/n(\mathrm{H})]$. Unlike $\logg$, $\logy$
is consistent across all four LAMOST studies (${\approx}-3.0$; \citealt{Lei2019}:
$-3.08 \pm 0.13$ at $1\sigma$). As a baseline, a wind-free control
(\texttt{W979}) adopting the \citet{Wu2018} inputs from their interpolated
binary ($2.0 + 1.4\,\Msun$, $P_{\mathrm{i}} = 97.9\,\mathrm{d}$) reproduces the
orbit and masses ($P = 1003.2\,\mathrm{d}$, $M_1 = 0.452\,\Msun$,
$M_2 = 1.445\,\Msun$), yet ignites helium before RLOF ends. Consequently, it
detaches with a thick hydrogen envelope
($M_{\mathrm{H}} = 1.63 \times 10^{-2}\,\Msun$) and remains on the cool blue
horizontal branch ($\Teff = 12\,400$--$15\,500\,\mathrm{K}$,
$R_1 = 0.45$--$0.92\,\Rsun$), well to the right of \citet{Lei2019} in
Figure~\ref{fig:mesa}a. Forming a hot sdB star at ${\sim}1004\,\mathrm{d}$ instead requires the helium
flash to occur after detachment, by which time mass loss has stripped the
hydrogen envelope to ${\sim}10^{-3}\,\Msun$.

To explore this regime, we screen a MESA grid of 50 initial binaries (179
core-helium-burning tracks) spanning $M_{\mathrm{i},1} = 1.26$--$2.10\,\Msun$,
$M_{\mathrm{i},2} = 1.35$--$1.48\,\Msun$, $P_{\mathrm{i}} = 60$--$291\,\mathrm{d}$,
and $Z = 0.004$--$0.030$, scoring each track by a six-dimensional (6D) profile
$\dchisq$ against these six observables. Beyond the wind-free baseline, the
grid explores \citet{Reimers1975} RGB winds ($\eta_{\mathrm{R}} = 0$--$0.65$),
atomic diffusion \mbox{\citep{Thoul1994}} in nine binaries, and, in most runs,
a $10^{-4}\,\Msun\,\mathrm{yr}^{-1}$ donor mass-transfer cap; all runs assume
an Eddington-limited point-mass accretor with non-conservative mass transfer
(Appendix~\ref{sec:app_mesa}). Under \citet{Lei2019}, four binaries pass the 6D
$95\%$ threshold ($\dchisq = 12.59$ for six degrees of freedom;
Table~\ref{tab:mesa_models}); rescreening against \citet{Zhao2026} leaves three
(only Track~B within $68.3\%$, at model $\logg = 5.45$, $\dchisq = 6.40$), and
none pass under \citet{Luo2021}. Figure~\ref{fig:mesa} illustrates the evolutionary histories of the two leading
solutions: Track~A ($1.925 + 1.40\,\Msun$, $P_{\mathrm{i}} = 93.75\,\mathrm{d}$,
weak winds; $\dchisq = 0.73$) and Track~B ($2.000 + 1.40\,\Msun$,
$P_{\mathrm{i}} = 129.0\,\mathrm{d}$, stronger RGB wind and extra mixing;
$\dchisq = 1.18$). Both tracks widen to $P \simeq 1004\,\mathrm{d}$ during RLOF
(Figure~\ref{fig:mesa}b), undergo post-detachment helium flashes with thin
residual hydrogen envelopes ($M_{\mathrm{H}} \approx 9 \times 10^{-4}\,\Msun$)
and settle onto the hot sdB locus (Figures~\ref{fig:constraints}b and
\ref{fig:mesa}a),
and reproduce the observed surface helium depletion ($\logy = -3.08 \pm 0.13$;
Figure~\ref{fig:mesa}c). They spend $32.4$--$33.0\,\mathrm{Myr}$ within the 6D
$68.3\%$ region (${\approx}20\%$ of their core-helium-burning lifetime;
Figure~\ref{fig:mesa}d).

Two physical caveats should be noted. First, the initial mass ratio
($M_{\mathrm{i},1}/M_{\mathrm{i},2} \approx 1.4$) lies near the critical mass
ratio for stable RLOF from an RGB donor with a deep convective envelope, where
mass transfer reaches the $10^{-4}\,\Msun\,\mathrm{yr}^{-1}$ ceiling (thick
segments in Figure~\ref{fig:mesa}b; \citealt{Ge2020,Temmink2023}), although the
uncapped Track~C still passes the 6D
$68.3\%$ threshold (Table~\ref{tab:mesa_models}). Second, because the companion is treated simply as an Eddington-limited point
mass, these tracks establish the feasibility of stable RLOF for a
${\sim}1.4\,\Msun$ compact accretor without distinguishing between an NS and a
massive WD companion.
\section{Discussion}
\label{sec:discussion}

Figure~\ref{fig:wide_sdb_context}b compares the published LAMOST solutions and
our MESA tracks in the $(M_1, P)$ plane with theoretical stable-RLOF relations:
the \citet{Chen2013} wide-sdB models across $Z = 0.001$--$0.02$ (including
atmospheric RLOF), the solar-metallicity \citet{Wu2018} sdB+NS sequence, and
the \citet{Rappaport1995} degenerate-core relation. Without evolutionary priors on $M_1$, the lowest LAMOST gravities
\citep{Zhang2025,Luo2021} give $M_1 = 0.20$--$0.29\,\Msun$, below the
${\approx}0.32\,\Msun$ core-helium-ignition floor \citep{Han2002,Han2003}.
The median sdB masses inferred from all three lower-gravity scales, including
$0.33\,\Msun$ for \citet{Zhao2026}, fall well below the $1004\,\mathrm{d}$
stable-RLOF prediction. For $Z \le 0.02$, lower-metallicity tracks in
\citet{Chen2013} shift toward \emph{higher} $M_1$ (and thus higher $M_2$) at
fixed period, so subsolar metallicity cannot bring these $0.20$--$0.33\,\Msun$
solutions onto the stable-RLOF branch. Because a $1004\,\mathrm{d}$
stable-RLOF He white dwarf would likewise require $M_1 \gtrsim 0.42\,\Msun$
\citep{Rappaport1995}, these low-mass solutions point either to a systematic
underestimate of $\logg$ in the spectral fits or to a non-standard pre-He-WD
state outside the $1004\,\mathrm{d}$ stable-RLOF channel. Stellar evolution
thus defines two companion-mass regimes (Figure~\ref{fig:constraints}c):
requiring core helium burning alone implies median $M_2 \gtrsim 1.30\,\Msun$,
whereas a $1004\,\mathrm{d}$ stable-RLOF progenitor places $M_1$ near
$0.42$--$0.47\,\Msun$ at solar metallicity (and higher at lower $Z$) and lifts
median $M_2$ to $1.40$--$1.45\,\Msun$, placing the \citet{Lei2019} solution
between the solar-metallicity sdB+NS and sdB+MS relations.

Under \citet{Lei2019} ($M_2 = 1.44^{+0.17}_{-0.15}\,\Msun$), the companion mass
sits at the canonical NS peak \mbox{\citep{Ozel2016}}, above observed
ultramassive white dwarfs \citep{Hollands2020,Caiazzo2021,Kilic2023}, and rises
further if the DR4 parallax bias is smaller in magnitude. Both core-collapse NS
formation followed by stable RLOF \mbox{\citep{Wu2018}} and accretion-induced
collapse of an ONe white dwarf \citep{Tauris2013} offer viable formation
pathways. Nevertheless, a single massive WD cannot yet be excluded, because a
$1.35\,\Msun$ companion still lies within $1\sigma$ even at $\logg = 5.50$. A
close pair of cool WDs with combined mass $M_2$ is also photometrically allowed
and can exceed the single-WD limit \citep{Munday2025}, although our binary
models do not test whether such an inner pair would survive RLOF from the sdB
progenitor.

In the $(q, P)$ plane (Figure~\ref{fig:wide_sdb_context}c), solved wide sdB+FGK
binaries \citep{Vos2019,Molina2026} typically span
$q = M_1/M_2 \approx 0.35$--$0.74$ and have noticeably eccentric orbits,
commonly attributed to RLOF or circumbinary-disk eccentricity pumping
\citep{Vos2015,Vos2017,Vos2020}. Alongside the near-circular candidate
BPS~BS~16981$-$0016 \citep{Geier2023,Arenou2026}, \pgstar{} occupies the
low-$q$, low-eccentricity edge ($q \approx 0.32$ under \citealt{Lei2019}, and
smaller at lower $\logg$; $e < 0.107$), overlapping the \citet{Wu2018} sdB+NS
locus. In this regime, any eccentricity imparted by an earlier supernova kick
can be tidally damped as the donor ascends the RGB \citep{Vos2015}. With a
larger astrometric mass function than BPS~BS~16981$-$0016 ($0.83$ versus
$0.67\,\Msun$) and $g$-mode pulsations that enable independent
light-travel-time tests, \pgstar{} is among the strongest wide sdB+NS
candidates identified to date.

That both \gaia{} candidates lie near $P \sim 10^3\,\mathrm{d}$ likely reflects
observational selection. In \citet{Wu2020}, sdB+NS binaries contribute at most
$0.3$--$0.5\%$ of all sdB binaries; most descend from ${\gtrsim}2.5\,\Msun$
donors with non-degenerate cores, with RLOF semi-amplitudes peaking near
$K_1 \approx 100$--$150\,\kms$, whereas NS+MS progenitors with
${\lesssim}2.0\,\Msun$ donors rarely reach the long pre-RLOF periods that wide
sdBs require. Because $a_0 \propto P^{2/3}/d$ grows with period, whereas astrometric coverage
drops once orbits exceed the ${\sim}5.5\,\mathrm{yr}$ DR4 baseline, \gaia{}
preferentially recovers this sparse, low-$K_1$ (${\sim}15$--$20\,\kms$) tail
that short-baseline RV surveys largely miss. With a ${\sim}2\,\Msun$ donor and
$P_{\mathrm{i}} \sim 90$--$130\,\mathrm{d}$, \pgstar{} occupies a rarely
populated corner of the predicted distribution; for a core-collapse NS, its
survival favors weak natal kicks \citep{Bray2018}. Combining \gaia{} DR4 astrometry with the archival systemic RV
($\gamma \approx +2\,\kms$; Appendix~\ref{sec:app_rv}) yields a corotating
Galactic disk orbit ($V_\phi \approx 222\,\kms$ and
local-standard-of-rest speed $|v_{\mathrm{LSR}}| \approx 20\,\kms$ at
$z \approx 0.72\,\mathrm{kpc}$; \citealt{Schonrich2010}), consistent with either a massive WD or a weakly
kicked NS. This disk membership is also compatible with the
${\sim}1\,\mathrm{Gyr}$ delay time of a ${\sim}2\,\Msun$ progenitor, at the
older end of the \citet{Wu2020} distribution.

With the orbital phase fixed by \gaia{} and a common RV zero point, the 18
archival velocities yield $K_1 = 18.0 \pm 2.1\,\kms$, consistent with the
\gaia{} prediction of $17.1 \pm 0.8\,\kms$ (Table~\ref{tab:archival_rv},
Figure~\ref{fig:archival_rv}a). Cross-survey zero-point offsets and sparse
sampling currently limit the precision of the orbital parallax. Targeted follow-up can resolve both
remaining uncertainties: high-S/N blue-optical spectroscopy to test
$\logg_{\mathrm{pred}}$ (Equation~\ref{eq:logg_pred}) and settle the LAMOST
gravity spread, and ${\sim}0.3\,\kms$ RV monitoring across the January~2027,
May~2028, and October~2029 quadratures (Figure~\ref{fig:archival_rv}b) to
measure a zero-point-free orbital parallax and tighten the companion mass. Deep
radio pulsar searches,\footnote{A SIMBAD link to \citet{McLaughlin1999} refers
to the unrelated calibrator B0813+482, not \pgstar{}.} \tess{} pulsation timing
(${\approx}786\,\mathrm{s}$ light-travel-time semi-amplitude;
\mbox{\citealt{Murphy2014}}; \mbox{\citealt{Ricker2015}}), and \gaia{} DR5 will
provide complementary constraints on the companion's nature and orbit.

Together, our astrometric, photometric, and evolutionary constraints establish
\pgstar{} as a benchmark wide sdB+compact-companion system: tightening its
surface gravity and parallax zero point will decide whether $M_2$ exceeds the
single-WD limit, while a pulsar detection would confirm an NS outright.

Tables~\ref{tab:sed_phot} and \ref{tab:archival_rv}, together with a
self-contained reproduction package (frozen observational inputs, row-level
archival-RV provenance, analysis scripts, and MESA extracts), will be archived
in a public repository upon publication.

\begin{acknowledgments}
We thank Xuefei Chen for helpful discussions. This work was completed in whole
or in part during the \gaia{} DR4 Hackathon, organized by the National
Astronomical Observatories of the Chinese Academy of Sciences (NAOC) and the
AI-Boosted Astronomical Computation \& Discovery Community, held
December~16--18, 2026, at the Cosmic Lounge Academic Bar in Beijing. This work
has made use of data
from the European Space Agency (ESA) mission
\gaia{},\footnote{\url{https://www.cosmos.esa.int/gaia}} processed by the
\gaia{} Data Processing and Analysis Consortium
(DPAC),\footnote{\url{https://www.cosmos.esa.int/web/gaia/dpac/consortium}}
funded by national institutions participating in the \gaia{} Multilateral
Agreement. Guoshoujing Telescope (LAMOST; \citealt{Cui2012}) is a National
Major Scientific Project built by the Chinese Academy of Sciences and operated
by the National Astronomical Observatories, Chinese Academy of Sciences.
Funding for SDSS-IV/SDSS-V \citep{Almeida2023} has been provided by the Alfred
P.~Sloan Foundation, the Heising-Simons Foundation, the NSF, and participating
institutions. This work uses data from J-PLUS \mbox{\citep{Cenarro2019}} obtained with
JAST80 at OAJ (CEFCA); Pan-STARRS1 \citep{Chambers2016}; the DESI Legacy
Imaging Surveys \citep{Dey2019} at KPNO and CTIO, NSF NOIRLab; the UKIRT
Hemisphere Survey \citep[UHS;][]{Dye2018}; 2MASS \citep{Skrutskie2006};
\wise{} \citep{Wright2010}, unWISE \citep{Schlafly2019}, and CatWISE2020
\citep{Marocco2021}; \galex{} \mbox{\citep{Morrissey2007}} at MAST; \tess{}
\citep{Ricker2015}; the Spanish Virtual Observatory (SVO) Filter Profile
Service \citep{Rodrigo2020}; and the
GAVO TheoSSA service \citep{Ringat2012}. Large language models (\mbox{OpenAI}, Google
Gemini) assisted with analysis scripting, consistency checks, and language
polishing; all scientific results, numerical verification, and conclusions are
the sole responsibility of the authors.
\end{acknowledgments}

\facilities{Gaia, LAMOST, Sloan, PS1, Mayall, GALEX, UKIRT, FLWO:2MASS, WISE, NOT, TESS}

\software{MESA \citep{Paxton2011,Paxton2013,Paxton2015,Paxton2018,Paxton2019,Jermyn2023},
          NumPy \mbox{\citep{Harris2020}},
          SciPy \citep{Virtanen2020},
          Matplotlib \citep{Hunter2007}}

\appendix
\counterwithin{figure}{section}
\counterwithin{table}{section}
\renewcommand{\thefigure}{\thesection\arabic{figure}}
\renewcommand{\thetable}{\thesection\arabic{table}}
\renewcommand{\theHfigure}{app.\thesection.\arabic{figure}}
\renewcommand{\theHtable}{app.\thesection.\arabic{table}}

\section{Astrometric Refit, Broadband Photometry, and Archival Radial Velocities}
\label{sec:app_data}

\subsection{\gaia{} DR4 Solution and Refit to Archived Transit-Binned Data}
\label{sec:app_astrom}

\begin{figure}[!t]
\centering
\includegraphics[width=0.95\columnwidth]{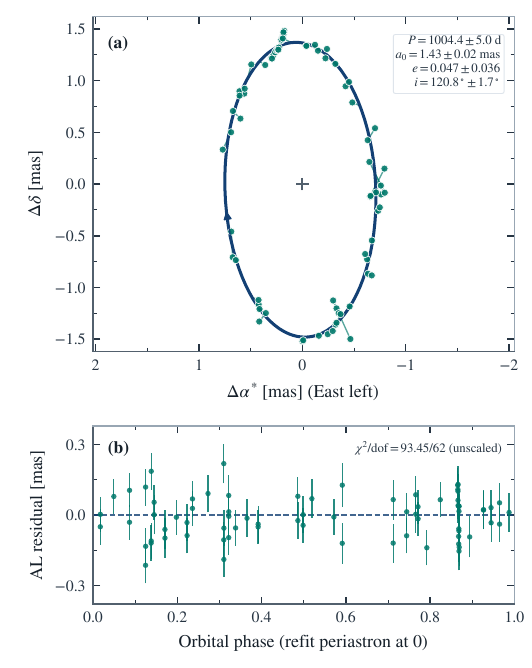}
\caption{Same-data astrometric refit to the 74 binned \gaia{} DR4 AL
transits archived by \citet{Taubenheim2026}.
(a)~Sky-projected photocenter ellipse (East left; cross: barycenter; arrow:
clockwise orbital motion) with the 74 transit epochs plotted as 1D AL residuals
projected along each scan angle $\psi_k$ (parameter-box uncertainties rescaled by
$1.23$).
(b)~Unscaled AL residuals and uncertainties versus refit orbital phase
($\chi^2/\mathrm{dof} = 93.45/62$, weighted rms $0.088\,\mathrm{mas}$).}
\label{fig:astrometry_refit}
\end{figure}

Table~\ref{tab:gaia_nss} lists the \gaia{} DR4 NSS catalog orbit
\citep{GaiaDR42026a,Arenou2026} and our same-data refit to 74
\gaia{}-derived, transit-binned along-scan (AL) observations archived by
\citet{Taubenheim2026} ($1844.3\,\mathrm{d}$, $\simeq 1.84$ cycles;
Figure~\ref{fig:astrometry_refit}). A blind $12.5$--$4800\,\mathrm{d}$
period search without RVs recovers the catalog orbit, and eight-block
leave-one-out (LOO) circular refits span $1001.2$--$1011.7\,\mathrm{d}$.
Because the eccentricity is consistent with zero (\citealt{Lucy1971},
$p = 0.595$), $T_{\mathrm{p}}$ and $\omega$ are nearly degenerate
($r = 0.9987$).

\subsection{Broadband Photometry, Extinction Maps, and Companion Checks}
\label{sec:app_phot}

Table~\ref{tab:sed_phot} compiles the 33 vetted primary bands (31 in our
fiducial optical--MIR fit plus two \galex{} Medium Imaging Survey [MIS] bands):
12 J-PLUS DR4 bands \citep{Cenarro2019}, SDSS DR18 $ugriz$
(\citealt{Doi2010}; \citealt{Almeida2023}),
Pan-STARRS1 (PS1) DR2 $grizy$ \citep{Chambers2016}, \gaia{} DR4 $\GBP, G, \GRP$ on
the official ESA \texttt{v3.5} photometric zero points (\citealt{Riello2021}; \mbox{\citealt{GaiaDR42026a}}), DESI
Legacy Imaging Surveys (LS) DR10 $z$ \citep{Dey2019} and Tractor-forced
unWISE $W1, W2$ (deblended from faint nearby galaxies, consistent with
CatWISE2020; \citealt{Wright2010,Schlafly2019,Marocco2021}), and UHS DR3 $JHK$
\citep{Hewett2006,Dye2018}. Replacing 2MASS \citep{Skrutskie2006} with UHS DR3 improves statistical $J, H$ precision by $8.3$--$10.8\times$ and replaces the 2MASS $\Ks$ upper limit with a ${\sim}39\sigma$ (${\sim}32\sigma$ with floors) $K$ detection, while Tractor-forced unWISE replaces blended AllWISE $W1, W2$. Standard calibration floors
($0.010$--$0.030\,\mathrm{mag}$ optical--MIR; $0.05/0.03\,\mathrm{mag}$
\galex{} far- and near-ultraviolet [FUV/NUV]) are added in quadrature (an added photometric jitter term
converges to zero), and synthetic magnitudes use exact SVO Filter Profile
Service\footnote{\url{http://svo2.cab.inta-csic.es/theory/fps/}}
passband integration \citep{Rodrigo2020,Jarrett2011}. Both \galex{} MIS bands
fall in the bright-end dead-time nonlinearity regime
(\mbox{\citealt{Morrissey2007}}; \citealt{Camarota2014}) and are corrected by
$-0.1247$ and $-0.1138\,\mathrm{mag}$ following \citet{Wall2019}, yielding
residuals of $-0.044$ and $+0.008\,\mathrm{mag}$ relative to 31-band CK04
($\chi^2/\mathrm{dof} = 39.7/31$ in the 33-band fit).

\begin{deluxetable}{lc}[!t]
\tabletypesize{\scriptsize}
\tablewidth{0pt}
\setlength{\tabcolsep}{3.2pt}
\tablecaption{\gaia{} DR4 Astrometric Solution and Refit to 74 Archived Transits\label{tab:gaia_nss}}
\tablehead{
\colhead{Parameter} & \colhead{Value}
}
\startdata
\multicolumn{2}{l}{\textit{\gaia{} DR4 NSS \texttt{Orbital} (\texttt{Elliptical}) catalog}} \\
Source ID & \texttt{931348922106072704} \\
Solution ID & \texttt{4329405996008423489} \\
R.A., Decl. (J2017.5) & $124.0329226^\circ$, $+48.0637941^\circ$ \\
Ecliptic $\beta$, Galactic $b$ (deg) & $+27.53$, $+33.64$ \\
$\mu_{\alpha^*}$, $\mu_\delta$ ($\masyr$) & $-3.895 \pm 0.017$, $-4.551 \pm 0.012$ \\
Raw parallax $\plxraw$ (mas) & $0.7171 \pm 0.0295$ \\
Tentative parallax bias (mas) & $-0.052143$ \\
Corrected parallax $\plxc$ (mas) & $0.7692 \pm 0.0303$ \\
Orbital period $P$ (d) & $1003.89 \pm 5.27$ \\
Semimajor axis $a_0$ (mas) & $1.4164 \pm 0.0228$ \\
Eccentricity $e$ ($95\%$ UL) & $0.0398 \pm 0.0391$ ($<0.107$) \\
Inclination $i$ (deg) & $121.23 \pm 1.81$ \\
$\omega$, $\Omega$ (deg) & $40.1 \pm 40.9$, $2.31 \pm 2.11$ \\
$T_{\mathrm{p}}$ (d, rel. J2017.5) & $-428.99 \pm 112.97$ \\
$N_{\mathrm{obs,AL}}$ ($N_{\mathrm{good,AL}}$) & 653 (609) \\
Significance / GoF / efficiency & $62.07$ / $2.40$ / $0.313$ \\
TUWE / jitter (mas) / flags & $1.077$ / $0.057$ / $0$ (\texttt{rv\_used}=0) \\
$(\rho_{\plxc,a_0}, \rho_{\plxc,P}, \rho_{a_0,P})$ & $(+0.212, +0.249, +0.238)$ \\
\hline
\multicolumn{2}{l}{\textit{Same-data 74-transit AL refit ($1844.3\,\mathrm{d}$ span)}} \\
5-parameter null $\chi^2$ & $8877.0$ \\
Circular $P_{\mathrm{circ}}$ (d) / $\chi^2$ & $1004.49$ / $96.03$ \\
Elliptical $P_{\mathrm{ell}}$ (d)\tablenotemark{a} & $1004.36 \pm 5.03$ \\
Elliptical $e$\tablenotemark{a} & $0.047 \pm 0.036$ \\
$a_0$ (mas) / $i$ (deg)\tablenotemark{a} & $1.427 \pm 0.021$ / $120.76 \pm 1.73$ \\
Raw parallax $\plxraw$ (mas)\tablenotemark{a} & $0.719 \pm 0.028$ \\
$\chi^2/\mathrm{dof}$ / wrms (mas) & $93.45/62$ / $0.088$ \\
8-block LOO $P_{\mathrm{circ}}$ (d) & $1001.2$--$1011.7$ \\
\enddata
\tablecomments{Corrected parallax $\plxc$ subtracts the DR4 tentative bias ($-0.052143\,\mathrm{mas}$ at $G = 15.18\,\mathrm{mag}$, $\GBP - \GRP = -0.29\,\mathrm{mag}$, $\beta = +27.53^\circ$) from $\plxraw$ ($\plxraw/\sigma_{\plxraw} = 24.3$) and adds a $7\,\mu\mathrm{as}$ external floor in quadrature \citep{Lindegren2026,GaiaBH2026b}. The $95\%$ eccentricity upper limit truncates the catalog Gaussian error at $e \ge 0$; GoF, TUWE, and \texttt{efficiency} ($0.313$; \citealt{Halbwachs2023}) all pass DR4 quality cuts.}
\tablenotetext{a}{Formal errors rescaled by $\sqrt{\chi^2/\mathrm{dof}} = 1.23$.}
\end{deluxetable}

At Galactic latitude $b = +33.64^\circ$ ($z \approx 720\,\mathrm{pc}$), our
fiducial $\ebv = 0.0573\,\mathrm{mag}$ sits between SF11
($0.0525\,\mathrm{mag}$, $\dchisq = +0.85$; \citealt{Schlafly2011}) and SFD98
\citep[$0.0610\,\mathrm{mag}$, $\dchisq = +0.51$;][]{Schlegel1998} when
profiling $\Teff$ under \citet{Lei2019}. Evaluated at each map's fixed central value, higher external dust maps incur
larger penalties: Bayestar19 ($0.0704 \pm 0.0157\,\mathrm{mag}$, scaling $0.080$
by $0.88$, $\dchisq = +6.5$; \mbox{\citealt{Green2019}}), \citet{Edenhofer2024}
($0.0717\,\mathrm{mag}$ via $0.829$ scaling from \mbox{\citealt{Zhang2023dust}}, map
ending at $1.25\,\mathrm{kpc}$, $\dchisq = +7.8$), unscaled
$0.080\,\mathrm{mag}$ \citep[$\dchisq = +19.6$;][]{Zhao2026}, and \gaia{} DR4
TGE (\mbox{\citealt{GaiaDR42026a}}; methodology of \citealt{Delchambre2023},
$A_0 = 0.2915 \pm 0.0243\,\mathrm{mag}$, converted via
$k_{\mathrm{G23}} = 3.1456$ to $0.0927 \pm 0.0077\,\mathrm{mag}$,
$\dchisq = +46.7$).

The four bands above $1.5\,\mu\mathrm{m}$ ($H, K, W1, W2$) sit $+1.1$ to
$+2.4\sigma$ fainter than single-star CK04 ($\chi^2_{\mathrm{IR}} = 14.3$),
possibly reflecting correlated IR calibration, Tractor background subtraction,
or subtle continuum offsets; we therefore report the $0.136\,\Msun$
observational bound (with a $0.05\,\mathrm{mag}$ infrared error floor) and the
$0.155\,\Msun$ zero-residual Asimov expected sensitivity \citep{Cowan2011}
alongside the nominal $0.092\,\Msun$ limit. Explicit companion tests exclude a $1.40\,\Msun$ F4V star
($\dchisq = 2.24 \times 10^5$), a $2 \times 0.70\,\Msun$ K5V pair
($2.13 \times 10^4$), and a $3 \times 0.47\,\Msun$ M1.5V triple
($5.16 \times 10^3$). By contrast, massive ONe WDs
($R_{\mathrm{WD}} = 0.0033$--$0.0055\,\Rsun$, ${\le}200\,\mathrm{kK}$) brighten
\galex{} FUV by ${\le}0.055\,\mathrm{mag}$ ($\dchisq \le 0.65$). For a
companion with $G$-band flux ratio $\ell = F_{G,2}/F_{G,1}$, photocenter
dilution reduces $a_0$ by $1 - a_0/(a_1/d) = (1 + M_1/M_2)\,\ell/(1 + \ell)$:
${\le}0.17\%$ (below $\sigma_{a_0}/a_0 = 1.61\%$) for allowed MS or cool
($15\,\mathrm{kK}$) WDs and $0.3$--$1.9\%$ for $100$--$200\,\mathrm{kK}$,
$1.2$--$1.35\,\Msun$ WDs. In the legacy TMAP+CCM89 \citep{Cardelli1989} optical/2MASS/\wise{} setup
\citep{Taubenheim2026}, omitting 2MASS $\Ks$ relaxes the $3\sigma$ limit to
$0.201\,\Msun$ (Figure~\ref{fig:sed}d), while treating its upper limit as a
detection introduces an artificial negative $\dchisq$ trough and relaxes the
$\chi^2_{\min} + 9$ bound to $0.334\,\Msun$.

\begin{deluxetable*}{llclcccc}[tp]
\tabletypesize{\scriptsize}
\tablewidth{0pt}
\setlength{\tabcolsep}{4.5pt}
\renewcommand{\arraystretch}{0.88}
\tablecaption{Vetted Broadband Photometry of \pgstar{} Used in the SED Analysis\label{tab:sed_phot}}
\tablehead{
\colhead{Survey} & \colhead{Filter} & \colhead{$\lambda_{\mathrm{piv}}$} & \colhead{System} & \colhead{$m_{\mathrm{raw}} \pm \sigma_{\mathrm{stat}}$} & \colhead{$\Delta m_{\mathrm{AB}}$} & \colhead{$m_{\mathrm{AB}} \pm \sigma_{\mathrm{tot}}$} & \colhead{$\Delta m$\tablenotemark{a}} \\
\colhead{} & \colhead{} & \colhead{($\mu\mathrm{m}$)} & \colhead{} & \colhead{(mag)} & \colhead{(mag)} & \colhead{(mag)} & \colhead{(mag)}
}
\startdata
\multicolumn{8}{l}{\textit{Primary bands ($N = 33$; 31 in fiducial optical--MIR fit)}} \\
\galex{} MIS & FUV & 0.1535 & AB & $14.4507 \pm 0.0041$ & $0.0000$ & $14.4507 \pm 0.0502$ & $+0.0809$ ($-0.0438$)\tablenotemark{b} \\
\galex{} MIS & NUV & 0.2301 & AB & $14.7303 \pm 0.0026$ & $0.0000$ & $14.7303 \pm 0.0301$ & $+0.1214$ ($+0.0076$)\tablenotemark{b} \\
J-PLUS DR4 & $u\mathrm{JAVA}$ & 0.3533 & AB & $14.8888 \pm 0.0075$ & $0.0000$ & $14.8888 \pm 0.0168$ & $+0.0125$ \\
SDSS DR18 & $u$ & 0.3557 & AB$_{\mathrm{SDSS}}$ & $14.9316 \pm 0.0189$ & $-0.0400$ & $14.8916 \pm 0.0275$ & $+0.0216$ \\
J-PLUS DR4 & J0378 & 0.3782 & AB & $14.9212 \pm 0.0076$ & $0.0000$ & $14.9212 \pm 0.0168$ & $-0.0027$ \\
J-PLUS DR4 & J0395 & 0.3939 & AB & $14.8550 \pm 0.0077$ & $0.0000$ & $14.8550 \pm 0.0169$ & $+0.0263$ \\
J-PLUS DR4 & J0410 & 0.4108 & AB & $14.7937 \pm 0.0061$ & $0.0000$ & $14.7937 \pm 0.0162$ & $-0.0197$ \\
J-PLUS DR4 & J0430 & 0.4303 & AB & $14.8641 \pm 0.0063$ & $0.0000$ & $14.8641 \pm 0.0163$ & $-0.0097$ \\
SDSS DR18 & $g$ & 0.4703 & AB$_{\mathrm{SDSS}}$ & $14.9938 \pm 0.0142$ & $0.0000$ & $14.9938 \pm 0.0207$ & $+0.0287$ \\
J-PLUS DR4 & $g\mathrm{SDSS}$ & 0.4790 & AB & $14.9921 \pm 0.0042$ & $0.0000$ & $14.9921 \pm 0.0156$ & $+0.0069$ \\
PS1 DR2 & $g$ & 0.4849 & AB & $15.0178 \pm 0.0038$ & $0.0000$ & $15.0178 \pm 0.0155$ & $+0.0164$ \\
\gaia{} DR4\tablenotemark{c} & $\GBP$ & 0.5119 & Vega & $15.0786 \pm 0.0019$ & $-0.0143$ & $15.0643 \pm 0.0102$ & $-0.0013$ \\
J-PLUS DR4 & J0515 & 0.5141 & AB & $15.0580 \pm 0.0066$ & $0.0000$ & $15.0580 \pm 0.0164$ & $-0.0261$ \\
SDSS DR18 & $r$ & 0.6176 & AB$_{\mathrm{SDSS}}$ & $15.3647 \pm 0.0120$ & $0.0000$ & $15.3647 \pm 0.0192$ & $-0.0018$ \\
PS1 DR2 & $r$ & 0.6201 & AB & $15.3760 \pm 0.0051$ & $0.0000$ & $15.3760 \pm 0.0159$ & $+0.0071$ \\
\gaia{} DR4\tablenotemark{c} & $G$ & 0.6214 & Vega & $15.1815 \pm 0.0003$ & $+0.0916$ & $15.2731 \pm 0.0100$ & $+0.0016$ \\
J-PLUS DR4 & $r\mathrm{SDSS}$ & 0.6257 & AB & $15.3640 \pm 0.0033$ & $0.0000$ & $15.3640 \pm 0.0154$ & $-0.0174$ \\
J-PLUS DR4 & J0660 & 0.6604 & AB & $15.5167 \pm 0.0072$ & $0.0000$ & $15.5167 \pm 0.0166$ & $-0.0050$ \\
SDSS DR18 & $i$ & 0.7490 & AB$_{\mathrm{SDSS}}$ & $15.6684 \pm 0.0172$ & $0.0000$ & $15.6684 \pm 0.0228$ & $-0.0085$ \\
PS1 DR2 & $i$ & 0.7535 & AB & $15.6838 \pm 0.0021$ & $0.0000$ & $15.6838 \pm 0.0151$ & $-0.0031$ \\
J-PLUS DR4 & $i\mathrm{SDSS}$ & 0.7656 & AB & $15.7050 \pm 0.0036$ & $0.0000$ & $15.7050 \pm 0.0154$ & $-0.0069$ \\
\gaia{} DR4\tablenotemark{c} & $\GRP$ & 0.7791 & Vega & $15.3585 \pm 0.0019$ & $+0.3530$ & $15.7115 \pm 0.0102$ & $-0.0003$ \\
J-PLUS DR4 & J0861 & 0.8610 & AB & $15.9344 \pm 0.0104$ & $0.0000$ & $15.9344 \pm 0.0183$ & $+0.0064$ \\
PS1 DR2 & $z$ & 0.8674 & AB & $15.9271 \pm 0.0036$ & $0.0000$ & $15.9271 \pm 0.0154$ & $-0.0064$ \\
SDSS DR18 & $z$ & 0.8947 & AB$_{\mathrm{SDSS}}$ & $15.8906 \pm 0.0211$ & $+0.0200$ & $15.9106 \pm 0.0291$ & $-0.0650$ \\
J-PLUS DR4 & $z\mathrm{SDSS}$ & 0.8965 & AB & $15.9603 \pm 0.0067$ & $0.0000$ & $15.9603 \pm 0.0164$ & $-0.0177$ \\
LS DR10 & $z$\tablenotemark{d} & 0.9200 & AB & $15.9921 \pm 0.0012$ & $0.0000$ & $15.9921 \pm 0.0150$ & $-0.0281$ \\
PS1 DR2 & $y$ & 0.9628 & AB & $16.1092 \pm 0.0082$ & $0.0000$ & $16.1092 \pm 0.0171$ & $+0.0190$ \\
UHS DR3 & $J$ & 1.2501 & Vega & $15.6272 \pm 0.0079$ & $+0.9380$ & $16.5652 \pm 0.0215$ & $+0.0083$ \\
UHS DR3 & $H$ & 1.6354 & Vega & $15.7400 \pm 0.0117$ & $+1.3790$ & $17.1190 \pm 0.0232$ & $+0.0471$ \\
UHS DR3 & $K$ & 2.2058 & Vega & $15.8054 \pm 0.0276$ & $+1.9000$ & $17.7054 \pm 0.0341$ & $+0.0367$ \\
LS DR10\tablenotemark{e} & $W1$ & 3.3682 & AB & $18.5837 \pm 0.0181$ & $0.0000$ & $18.5837 \pm 0.0309$ & $+0.0555$ \\
LS DR10\tablenotemark{e} & $W2$ & 4.6179 & AB & $19.3928 \pm 0.0724$ & $0.0000$ & $19.3928 \pm 0.0784$ & $+0.1883$ \\
\enddata
\tablecomments{Vega-to-AB offsets satisfy $m_{\mathrm{AB}} = m_{\mathrm{raw}} + \Delta m_{\mathrm{AB}}$ \citep{Hewett2006,Doi2010,Jarrett2011,Riello2021,GaiaDR42026a}. Excluded flags: 2MASS $\Ks$ (\texttt{ph\_qual=ABU}, \texttt{rd\_flg=220}); LS DR10 $g, r$ (\texttt{allmask=2}). Retained \galex{} MIS NUV carries \texttt{nuv\_artifact=256} without photometric degradation.}
\tablenotetext{a}{Residual $m_{\mathrm{obs}} - m_{\mathrm{mod}}$ relative to 31-band CK04 ($\ebv = 0.0573\,\mathrm{mag}$, $\theta = 0.7134\,\mu\mathrm{as}$).}
\tablenotetext{b}{Extrapolated from 31-band fit; parentheses show residuals after the \citet{Wall2019} dead-time correction ($14.3259, 14.6165\,\mathrm{AB}$).}
\tablenotetext{c}{Recomputed from raw DR4 electron fluxes with official ESA \texttt{v3.5} zero points (archive \texttt{v3.4} Vega values: $15.0726, 15.1779, 15.3585$).}
\tablenotetext{d}{\,\texttt{allmask\_z=0}; dropping LS~$z$ shifts $R_1$ by $-0.08\%$.}
\tablenotetext{e}{Tractor-forced unWISE AB fluxes integrated with energy-integrating response.}
\end{deluxetable*}

\subsection{Spectroscopic Catalog Selection and Archival Radial Velocities}
\label{sec:app_rv}

Table~\ref{tab:obs_masses} omits older low-$\Teff$ catalog entries
\citep{Geier2017} and superseded LAMOST DR5 parameters \citep{Luo2019}; for
\citet{Luo2021}, it lists the first of two LAMOST DR7 entries, as the second
($\logg = 5.30 \pm 0.02$) yields virtually identical masses
($M_2 = 1.249^{+0.145}_{-0.125}\,\Msun$). In SDSS-V DR19/DR20 BOSS~Net \citep{Almeida2023}, all 13 visits and the coadd
($\Teff = 24\,113 \pm 247\,\mathrm{K}$, $\logg = 5.40 \pm 0.03$, visit median
$5.59$) carry the metallicity flag \texttt{result\_flags = 8}
(\texttt{UNRELIABLE\_FE\_H}), which triggers the overall quality flag at
$\logg > 5$ and excludes these atmospheric solutions from
Table~\ref{tab:obs_masses}. The flag does not apply to the RVs, although
template and zero-point systematics remain: the
13-visit BOSS cluster sits ${\sim}2.7\sigma$ above the \gaia{} curve
($+9.5 \pm 3.5\,\kms$; $+10.8 \pm 3.5\,\kms$ relative to $\gamma$), consistent
with a survey zero-point offset. In Table~\ref{tab:archival_rv}, assigning the
three LAMOST spectra to their distinct MJDs also resolves the duplicated HJD in
\citet{Zhang2023}.

\begin{figure*}[!tp]
\centering
\includegraphics[width=0.86\textwidth]{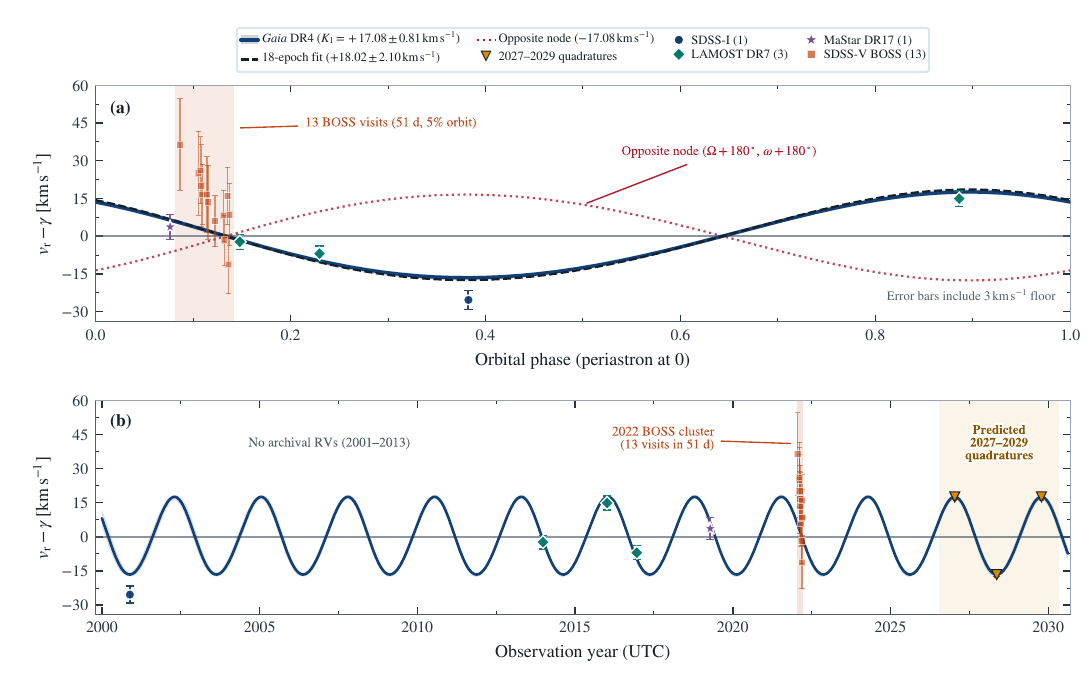}
\caption{Archival radial velocities of \pgstar{} compared with the \gaia{} DR4
orbit (18 epochs, Table~\ref{tab:archival_rv}, including a $3\,\kms$ systematic
floor).
(a)~Phase-folded velocities relative to the shared systemic velocity
($\gamma = +2.02 \pm 1.38\,\kms$), comparing the \gaia{} prediction
($K_1 = +17.08 \pm 0.81\,\kms$, navy with $1\sigma$ covariance band), the
18-epoch fit ($+18.02 \pm 2.10\,\kms$, dashed black), and the opposite-node
reflection (dotted red); shading marks the 51-day BOSS cluster.
(b)~The same velocities versus calendar year (2000--2030), showing the
propagated \gaia{} $1\sigma$ band and upcoming 2027--2029 quadrature targets
(gold triangles).}
\label{fig:archival_rv}
\end{figure*}

In the 18-epoch shared-zero-point fit (Figure~\ref{fig:archival_rv}), fixing
$K_1$ to \gaia{} gives $\dchisq = 73.3$ over constant velocity ($73.5$ for free
$K_1 = +18.02 \pm 2.10\,\kms$,
$\varpi_{\mathrm{orb}} = 0.729 \pm 0.087\,\mathrm{mas}$), favoring the catalog
node. The 17 \citet{Wilson2026} epochs give $K_1 = +18.28 \pm 2.14\,\kms$
($\varpi_{\mathrm{orb}} = 0.719 \pm 0.086\,\mathrm{mas}$), while per-survey
zero-point ($+14.30 \pm 2.60\,\kms$,
$\varpi_{\mathrm{orb}} = 0.919 \pm 0.169\,\mathrm{mas}$, absorbing single-epoch
SDSS-I and MaStar points) and BOSS-excluded fits span
$K_1 = +14.3$--$17.5\,\kms$.

\begin{deluxetable*}{llrrr@{\hspace{10pt}}llrrr}[tp]
\tabletypesize{\scriptsize}
\tablewidth{0pt}
\setlength{\tabcolsep}{2.8pt}
\renewcommand{\arraystretch}{0.94}
\tablecaption{Compiled Archival Radial-Velocity Epochs of \pgstar{}\label{tab:archival_rv}}
\tablehead{
\colhead{ID} & \colhead{Survey / Source} & \colhead{MJD} & \colhead{$v_{\mathrm{r}}$} & \colhead{$\sigma_{v_{\mathrm{r}}}$} & \colhead{ID} & \colhead{Survey / Source} & \colhead{MJD} & \colhead{$v_{\mathrm{r}}$} & \colhead{$\sigma_{v_{\mathrm{r}}}$} \\
\colhead{} & \colhead{Identifier} & \colhead{(UTC label)} & \colhead{($\kms$)} & \colhead{($\kms$)} & \colhead{} & \colhead{Identifier} & \colhead{(UTC label)} & \colhead{($\kms$)} & \colhead{($\kms$)}
}
\startdata
\texttt{SDSS-SO} & SDSS-I SpecObjAll & 51868.0 & $-23.34$ & 2.21 & \texttt{B-59625} & SDSS-V DR19 BOSS Net\tablenotemark{c} & 59625.0 & $+18.63$ & 11.59 \\
\texttt{L-198809068} & LAMOST DR7 LRS\tablenotemark{a} & 56652.0 & $-0.23$ & 0.26 & \texttt{B-59630} & SDSS-V DR19 BOSS Net\tablenotemark{c} & 59630.0 & $+18.56$ & 14.77 \\
\texttt{L-401609068} & LAMOST DR7 LRS\tablenotemark{a} & 57393.0 & $+16.94$ & 0.45 & \texttt{B-59631} & SDSS-V DR19 BOSS Net\tablenotemark{c} & 59631.0 & $+15.54$ & 14.39 \\
\texttt{L-496309068} & LAMOST DR7 LRS\tablenotemark{a} & 57738.0 & $-4.90$ & 0.50 & \texttt{B-59638} & SDSS-V DR19 BOSS Net\tablenotemark{c} & 59638.0 & $+8.02$ & 9.68 \\
\texttt{MS-58588} & SDSS MaStar DR17\tablenotemark{b} & 58588.0 & $+5.68$ & 3.84 & \texttt{B-59647} & SDSS-V DR19 BOSS Net\tablenotemark{c} & 59647.0 & $+10.21$ & 9.71 \\
\texttt{B-59602} & SDSS-V DR19 BOSS Net\tablenotemark{c} & 59602.0 & $+38.41$ & 17.96 & \texttt{B-59648} & SDSS-V DR19 BOSS Net\tablenotemark{c} & 59648.0 & $+0.38$ & 9.60 \\
\texttt{B-59621} & SDSS-V DR19 BOSS Net\tablenotemark{c} & 59621.0 & $+27.06$ & 16.37 & \texttt{B-59651} & SDSS-V DR19 BOSS Net\tablenotemark{c} & 59651.0 & $+18.02$ & 11.08 \\
\texttt{B-59623} & SDSS-V DR19 BOSS Net\tablenotemark{c} & 59623.0 & $+28.20$ & 12.95 & \texttt{B-59652} & SDSS-V DR19 BOSS Net\tablenotemark{c} & 59652.0 & $-9.18$ & 11.29 \\
\texttt{B-59624} & SDSS-V DR19 BOSS Net\tablenotemark{c} & 59624.0 & $+22.10$ & 16.01 & \texttt{B-59653} & SDSS-V DR19 BOSS Net\tablenotemark{c} & 59653.0 & $+10.58$ & 12.08 \\
\enddata
\tablecomments{The 17 SDSS-I, LAMOST, and BOSS rows follow \citet{Wilson2026} (integer-day UTC labels; fractional-day $\mathrm{BJD}_{\mathrm{TDB}}$ timestamps, where available, are provided in the archived provenance file). Fixed-phase fits (Section~\ref{sec:discussion}) add a $3\,\kms$ systematic floor in quadrature.}
\tablenotetext{a}{Formal LAMOST DR7 Low-Resolution Spectrograph (LRS) \texttt{obsid} encoded in \texttt{ID}; catalog formal errors ($0.26$--$0.50\,\kms$) underestimate true $R \approx 1800$ systematics, so the $3\,\kms$ floor dominates weights.}
\tablenotetext{b}{From \citet{Taubenheim2026}.}
\tablenotetext{c}{Carry \texttt{result\_flags = 8} (Appendix~\ref{sec:app_rv}).}
\end{deluxetable*}

\section{Systematic Sensitivity and MESA Grid Details}
\label{sec:app_sys}

\subsection{Joint Sampling Details and Exact Nonlinear Sensitivity Tests}
\label{sec:app_sens}

Joint posteriors in Section~\ref{sec:methods} use importance sampling (up to
$N = 5.2 \times 10^5$ Sobol draws in primary runs; pseudorandom draws in
auxiliary checks) with flat priors in
$(\Teff, \ebv, \ln\theta, \logg, \plxc, a_0, P)$ and $\rho(\Teff, \logg) = 0$,
plus exact 1D/2D profile likelihoods. Shared parallax couples $R_1$ and $\fast$ at $\rho = 0.89$--$0.91$ ($0.89$ for
\citealt{Lei2019}), inducing $\rho(M_1, M_2) = 0.79$ for \mbox{\citet{Lei2019}} ($0.78$ for
\citealt{Zhao2026}). Under the fiducial \citet{Lei2019} fit, $\sigma_{\plxc}/\plxc = 3.94\%$
supplies $92.7\%$ of the $R_1$ variance ($\sigma_\theta/\theta = 1.11\%$), and
secondary derived quantities are
$L_1 = 12.98^{+1.32}_{-1.17}\,\Lsun$, $a_1 = 1.841^{+0.075}_{-0.069}\,\mathrm{au}$,
$a = 2.430^{+0.092}_{-0.086}\,\mathrm{au}$, and $M_1/M_2 = 0.319^{+0.028}_{-0.026}$
(linearized $\fast$ error $0.099\,\Msun$). Table~\ref{tab:sensitivity} and Figure~\ref{fig:constraints}c,d summarize our
systematic checks. Extrapolating $\partial\theta/\partial\logg$ to
$\logg = 5.5$ shifts $\theta$ by $+0.4\%$, and the matched 19-band CK04 control
shifts $R_1$ by $+0.86\%$ versus $+0.41\%$ for \citet{Pacheco2021}, showing
optical-only band selection drives the shift while NLTE blanketing partly
cancels it. Alternative \mbox{\citet{Lei2019}} error conversions (including the
three-parameter diagonal scaling by $1/\sqrt{\chi^2_{3,0.60}} = 0.583$, with
$M_1$ errors $+0.047/{-}0.041\,\Msun$ versus $+0.060/{-}0.053\,\Msun$ for
literal $60\%$) and $\rho(\Teff, \logg) = \pm 0.5$ change median $M_2$ by
${\le}0.008\,\Msun$, and adding an extra
$\sigma_{\logg,\mathrm{sys}} = 0.05$--$0.10\,\mathrm{dex}$ shifts median $M_2$
by ${\le}0.004\,\Msun$ while widening its $1\sigma$ uncertainties to
$+0.18/{-}0.16$ and $+0.21/{-}0.18\,\Msun$. Finally, scanning the parallax bias
from $-0.070$ to $0.000\,\mathrm{mas}$ (retaining the $7\,\mu\mathrm{as}$
floor) lifts median $M_2$ from $1.35$ to $1.73\,\Msun$ under \citet{Lei2019}
($1.74\,\Msun$ without the floor, where $P(M_2 \le 1.38\,\Msun) = 2.0\%$ and
$\dchisq = 5.09$ at $1.35\,\Msun$) and from $1.22$ to $1.58\,\Msun$ under
\citet{Zhao2026}.

\begin{deluxetable*}{@{}lccccccc@{}}[tp]
\tabletypesize{\scriptsize}
\tablewidth{0pt}
\setlength{\tabcolsep}{2.8pt}
\renewcommand{\arraystretch}{0.96}
\tablecaption{Exact Nonlinear Systematic Sensitivity of SED Parameters, Component Masses, and Stable-RLOF Benchmark Tests\label{tab:sensitivity}}
\tablehead{
\colhead{Configuration} & \colhead{$\Teff$} & \colhead{$\ebv$} & \colhead{$\chi^2/\mathrm{dof}$} & \colhead{$R_1$} & \colhead{$M_1$} & \colhead{$M_2$} & \colhead{$\dchisq_{\mathrm{W18}}$\tablenotemark{a}} \\
\colhead{} & \colhead{(K)} & \colhead{(mag)} & \colhead{(phot)} & \colhead{($\Rsun$)} & \colhead{($\Msun$)} & \colhead{($\Msun$)} & \colhead{(2D)}
}
\startdata
\multicolumn{8}{l}{\textit{Atmosphere grid, reddening, and error-prescription checks (\citealt{Lei2019}, $\plxc = 0.7692 \pm 0.0303\,\mathrm{mas}$)}} \\
\textbf{Fiducial (31b CK04, $\plxc$)} & \textbf{24\,532} & \textbf{0.0573} & \textbf{38.9/29} & $\mathbf{0.1994^{+0.0084}_{-0.0078}}$ & $\mathbf{0.459^{+0.067}_{-0.058}}$ & $\mathbf{1.439^{+0.171}_{-0.148}}$ & \textbf{0.060} \\
\citet{Pacheco2021}, 19b & 25\,036 & 0.0641 & 10.5/17 & $0.2003^{+0.0085}_{-0.0079}$ & $0.463^{+0.068}_{-0.059}$ & $1.443^{+0.171}_{-0.149}$ & 0.096 \\
CK04 matched 19-band & 24\,421 & 0.0602 & 12.1/17 & $0.2011^{+0.0085}_{-0.0079}$ & $0.467^{+0.068}_{-0.059}$ & $1.447^{+0.172}_{-0.149}$ & 0.144 \\
TMAP pure-H (31b NLTE) & 25\,485 & 0.0524 & 37.6/29 & $0.2016^{+0.0085}_{-0.0079}$ & $0.469^{+0.069}_{-0.059}$ & $1.450^{+0.172}_{-0.149}$ & 0.172 \\
CK04 $[\mathrm{M/H}]=-0.5$ (31b) & 24\,970 & 0.0559 & 40.1/29 & $0.2004^{+0.0085}_{-0.0079}$ & $0.464^{+0.068}_{-0.059}$ & $1.443^{+0.173}_{-0.148}$ & 0.104 \\
CK04 + \galex{} (33b) & 24\,599 & 0.0578 & 39.7/31 & $0.1991^{+0.0084}_{-0.0078}$ & $0.457^{+0.067}_{-0.058}$ & $1.438^{+0.171}_{-0.148}$ & 0.048 \\
CK04 $R_V=2.5/3.5$ & 24\,763/24\,359 & 0.0640/0.0530 & 31.9/43.8 & $0.1964$/$0.2013$ & $0.445$/$0.468$ & $1.425$/$1.448$ & 0.02/0.15 \\
Shared survey cov.\tablenotemark{b} & 24\,436 & 0.0597 & 50.9/29 & $0.2007^{+0.0084}_{-0.0078}$ & $0.465^{+0.068}_{-0.059}$ & $1.445^{+0.172}_{-0.149}$ & 0.118 \\
Literal $60\%$/3-par.\ diag. & 24\,561/24\,647 & 0.0576/0.0585 & 38.9/39.0 & $0.1993$/$0.1990$ & $0.458$/$0.456$ & $1.438$/$1.436$ & 0.07/0.10 \\
Bias floor $0.020\,\mathrm{mas}$ & 24\,532 & 0.0573 & 38.9/29 & $0.1995^{+0.0099}_{-0.0091}$ & $0.459^{+0.072}_{-0.061}$ & $1.439^{+0.201}_{-0.169}$ & 0.057 \\
\hline
\multicolumn{8}{l}{\rule[-0.7ex]{0pt}{3.1ex}\textit{Uncorrected \gaia{} DR4 parallax ($\plxraw = 0.7171 \pm 0.0295\,\mathrm{mas}$, $d_{\mathrm{raw}} = 1395\,\mathrm{pc}$, $\fast = 1.020^{+0.137}_{-0.117}\,\Msun$; exact nonlinear profile)}} \\
\citet{Lei2019}, $\plxraw$ & 24\,527 & 0.0573 & 38.9/29 & $0.2139^{+0.0095}_{-0.0087}$ & $0.528^{+0.078}_{-0.068}$ & $1.737^{+0.215}_{-0.185}$ & 2.72 \\
\citet{Zhao2026}, $\plxraw$ & 24\,480 & 0.0568 & 38.9/29 & $0.2142^{+0.0093}_{-0.0086}$ & $0.384^{+0.051}_{-0.045}$ & $1.577^{+0.194}_{-0.167}$ & 10.84 \\
\citet{Luo2021}, $\plxraw$\tablenotemark{c} & 24\,823 & 0.0602 & 39.4/29 & $0.2125^{+0.0092}_{-0.0085}$ & $0.329^{+0.038}_{-0.033}$ & $1.513^{+0.184}_{-0.159}$ & 34.86 \\
\enddata
\tablecomments{Exact nonlinear whitened SED likelihood and full $3 \times 3$ \gaia{} covariance (raw covariance without the $7\,\mu\mathrm{as}$ floor for $\plxraw$). The 19-band \citet{Pacheco2021} grid is NLTE, and the 33-band CK04 row uses dead-time-corrected \galex{}. Paired rows list medians for both endpoints ($\mathrm{dof} = 29$), with fractional $1\sigma$ widths matching adjacent fiducial rows (error-conversion details in Appendix~\ref{sec:app_sens}).}
\tablenotetext{a}{Exact 2D observational profile $\dchisq$ at the \citet{Wu2018} masses $(0.4518, 1.4451)\,\Msun$.}
\tablenotetext{b}{Off-diagonal intra-survey photometric covariance ($0.5\,s_{\mathrm{sys},i}s_{\mathrm{sys},j}$) on the systematic-floor component.}
\tablenotetext{c}{Entry~1 of \citet{Luo2021}; entry~2 gives $M_2 = 1.514^{+0.183}_{-0.158}\,\Msun$ ($\dchisq_{\mathrm{W18}} = 60.16$).}
\end{deluxetable*}

\subsection{MESA Setup, Screening Summary, and Rate-Cap Tests}
\label{sec:app_mesa}

\begin{deluxetable*}{llccccccccc}[tp]
\tabletypesize{\scriptsize}
\tablewidth{0pt}
\setlength{\tabcolsep}{3.5pt}
\renewcommand{\arraystretch}{1.00}
\tablecaption{Best-Fitting Core-Helium-Burning Epochs for the Four Initial Binaries Passing the Six-Dimensional $95\%$ Threshold\label{tab:mesa_models}}
\tablehead{
\colhead{Track} & \colhead{Init. Masses} & \colhead{$P_{\mathrm{i}}$} & \colhead{Present Masses} & \colhead{$P$} & \colhead{$\Teff$} & \colhead{$R_1$} & \colhead{$\logg$} & \colhead{$\logy$} & \colhead{$\dchisq$} & \colhead{Win.$_{<7.04}$\tablenotemark{a}} \\
\colhead{} & \colhead{($\Msun$)} & \colhead{(d)} & \colhead{($\Msun$)} & \colhead{(d)} & \colhead{(K)} & \colhead{($\Rsun$)} & \colhead{(cgs)} & \colhead{(dex)} & \colhead{(6D)} & \colhead{(Myr)}
}
\startdata
\textbf{A} (\texttt{DLW20}) & $\mathbf{1.925 + 1.40}$ & \textbf{93.75} & $\mathbf{0.443 + 1.453}$ & \textbf{1005.93} & \textbf{24\,782} & \textbf{0.1997} & \textbf{5.483} & $\mathbf{-3.081}$ & \textbf{0.73} & \textbf{32.40} \\
\textbf{B} (\texttt{DR65M}) & $\mathbf{2.000 + 1.40}$ & \textbf{129.00} & $\mathbf{0.430 + 1.427}$ & \textbf{1000.89} & \textbf{24\,305} & \textbf{0.2015} & \textbf{5.463} & $\mathbf{-3.065}$ & \textbf{1.18} & \textbf{33.00} \\
C (\texttt{DN147K}) & $1.925 + 1.47$ & 83.20 & $0.443 + 1.531$ & 1002.96 & 24\,661 & 0.2090 & 5.444 & $-2.875$ & 5.81 & 13.05 \\
D (\texttt{DQ0}) & $1.260 + 1.40$ & 147.00 & $0.474 + 1.450$ & 998.72 & 25\,085 & 0.2052 & 5.489 & $-3.050$ & 9.20 & 0 (0.60) \\
\enddata
\tablecomments{Tracks~A--C use $Z = 0.020, Y = 0.280$; Track~D uses $Z = 0.007, Y = 0.254$. All four include atomic diffusion; Track~C is uncapped and Track~D remains below the $10^{-4}\,\Msun\,\mathrm{yr}^{-1}$ ceiling. Reference 6D thresholds are $7.04$ ($68.3\%$) and $12.59$ ($95\%$). Run labels in parentheses identify archived tracks in the reproduction package.}
\tablenotetext{a}{Longest continuous 6D window below $7.04$ (parenthesis for Track~D: below $12.59$).}
\end{deluxetable*}

Our MESA \texttt{r7684} archive matches the code version of \citet{Wu2018} and
comprises 50 initial binaries and 179 core-helium-burning tracks, including nine
binaries with atomic diffusion. Mass transfer adopts the \mbox{\citet{Ritter1988}}
prescription (cross-checked with \mbox{\citealt{Kolb1990}}) under Eddington-limited
non-conservative accretion ($1 - \beta = 0.9$ below
$\dot{M}_{\mathrm{Edd}} = 10^{-8}\,\Msun\,\mathrm{yr}^{-1}$), isotropic
re-emission from the accretor ($\alpha = \delta = 0$), and an imposed
$10^{-4}\,\Msun\,\mathrm{yr}^{-1}$ donor mass-transfer ceiling in most runs.
The 6D screening evaluates detached, thermally equilibrated core-helium-burning steps
($0.05 \le Y_{\mathrm{c}} \le 0.93$, $|\log_{10}(L_{\mathrm{nuc}}/L)| \le 0.03$)
against each spectroscopic scale while optimizing $\ebv$ and $\varpi$ against the 31-band SED
and \gaia{} covariance. Surface $\logy$ is taken from the outermost mesh zone
(\texttt{diffusion\_min\_dq\_at\_surface} $= 10^{-9}$) for Tracks~A--D and the
outer $10^{-8}$ mass fraction otherwise; without radiative levitation this is
an evolutionary proxy rather than a photospheric model
\citep{Hu2011,Michaud2011}. Paired wind-free MESA \texttt{r24.08.1} checks shift $P_{\mathrm{i}}$ slightly
without altering feasibility, and \texttt{W979} ($2.0 + 1.4\,\Msun$,
$P_{\mathrm{i}} = 97.9\,\mathrm{d}$) reproduces the \mbox{\citet{Wu2018}}
$P_{\mathrm{i}} = 90$--$100\,\mathrm{d}$ blue-horizontal-branch tracks (their
Table~1, Figure~3).

Table~\ref{tab:mesa_models} summarizes the four initial binaries passing the 6D
$95\%$ threshold ($\dchisq = 12.59$): Track~A pairs a weak RGB wind
($\eta_{\mathrm{R}} = 0.02$) with a mild post-stripping wind, Track~B adopts a
stronger RGB wind ($\eta_{\mathrm{R}} = 0.65$) with core-helium extra mixing,
Track~C uses uncapped \mbox{\citet{Kolb1990}} overflow, and Track~D
($Z = 0.007$) stays below the rate ceiling. Removing the rate cap slightly thins the hydrogen envelope, though uncapped
Track~C still reproduces the sdB structure and orbit. Deep-convective RGB donors near $q_{\mathrm{i}} = M_{\mathrm{i},1}/M_{\mathrm{i},2} \approx 1.4$
sit near the stable-RLOF boundary in adiabatic and optically thick models
\citep{Ge2020,Ge2024,Pavlovskii2015,Temmink2023}. The minimum-$\dchisq$
solution family is robust across \citet{Lei2019} error and photometric
variants, and a $3\times$ smaller maximum timestep confirms $68.3\%$-window
convergence. Degenerate donors at $Z = 0.01$--$0.015$ are not systematically
sampled; MESA inlists and outputs are archived in the reproduction package.

\bibliography{references}
\bibliographystyle{aasjournalv7}

\end{document}